\documentclass[11pt,a4paper]{article}
\pdfoutput=1
\usepackage{jheppub}
\usepackage[T1]{fontenc}
\usepackage{graphicx,color,float}
\usepackage{multirow}
\usepackage{amsmath,amsfonts,amssymb}
\usepackage{booktabs}
\usepackage{xcolor}
\usepackage[compat=1.1.0]{tikz-feynman}
\tikzfeynmanset{warn luatex=false}
\newcommand{\Caphi}{C_{a\phi}}
\newcommand{\CWW}{C_{WW}}
\newcommand{\CBB}{C_{BB}}
\newcommand{\CGG}{C_{GG}}
\newcommand{\fa}{f_a}
\newcommand{\ma}{m_a}
\newcommand{\mgg}{m_{\gamma\gamma}}
\newcommand{\pT}{p_T}
\newcommand{\dR}{\Delta R}
\newcommand{\Zas}{Z_{\rm Asimov}}
\newcommand{\ttgg}{t\bar{t}\gamma\gamma}
\newcommand{\Lint}{\mathcal{L}}
\newcommand{\ifb}{\,\mathrm{fb}^{-1}}
\newcommand{\GeV}{\,\mathrm{GeV}}
\newcommand{\TeV}{\,\mathrm{TeV}}

\title{\boldmath Disentangling interference among ALP operators at the LHC with machine learning}

\author[a,b]{Kingman Cheung,}
\emailAdd{cheung@phys.nthu.edu.tw}
\affiliation[a]{Department of Physics, National Tsing Hua University, Hsinchu 300, Taiwan}
\affiliation[b]{Center for Theory and Computation, National Tsing Hua University, Hsinchu 300, Taiwan}

\author[a,b]{C.J.~Ouseph}
\emailAdd{ouseph444@gmail.com}

\date{\today}

\abstract{We study the production of an axion-like particle (ALP) in association with a top quark, a $\bar{b}$-jet and a light jet at the LHC, $pp\to t\bar{b}ja$ with $a\to\gamma\gamma$. The process depends on three dimension-five couplings, $\Caphi$, $\CWW$ and $\CGG$. Since the amplitude is linear in each coupling, every rate and distribution is a sum of three squared terms and three interference terms. We extract these six components from 15 simulated coupling points, with bin-by-bin histogram fits and with a multi-class gradient-boosted classifier, for $m_a=25$, $50$ and $100\GeV$. In leave-one-out tests at $m_a=50\GeV$, the mean $\chi^2/\mathrm{ndf}$ is $1.00$ for the histograms and $1.21$ for the classifier, whose errors are about half of the histogram ones. A boosted decision tree improves the Asimov significance over a cut-based selection by $10\%$ to $34\%$ at all 15 points and all three masses. For $\sqrt{s}=14\TeV$ and $3000\ifb$, we estimate the $95\%$ C.L. allowed region in the $(\CGG,\Caphi)$ plane from Asimov data. At $m_a=50\GeV$ the two template methods agree on the allowed area within $-0.9\%$ to $+5.5\%$. Compared with a rate-only measurement with tight cuts, the shape information reduces the allowed area by up to $34\%$ at $50\GeV$, $55\%$ at $100\GeV$ and $8\%$ at $25\GeV$. The interference terms involving $\Caphi$ shift the best-fit point, but they neither change the size of the allowed region nor fix the sign of $\Caphi$. 
Here we emphasize that we illustrate the methodology of 
extracting the cross-section components, because
the reference benchmarks with $\fa=10\TeV$ are excluded by the existing limits: by the photon limit for $\CGG=0$, which requires $\fa\gtrsim 13$--$45\TeV$, and by the gluon-fusion diphoton limit for $\CGG=\pm1$, which requires $\fa\gtrsim 720\TeV$ for $\Caphi=10$. The only region that the fit can still probe is $m_a=100\GeV$ with $\CGG=0$.

}


\begin{document}
\maketitle
\raggedbottom

\section{Introduction}
\label{sec:intro}

Axion-like particles (ALPs) are pseudoscalar pseudo-Nambu--Goldstone bosons of
an approximate global symmetry that is spontaneously broken at a scale $f_a$
well above the electroweak scale. They arise in many extensions of the Standard
Model (SM)~\cite{Preskill1983,Abbott1983,Dine1983,Bagger1994,Svrcek2006,Arvanitaki2010,Cicoli2012,Visinelli2019,Chang2000,BasteroGil2021}. The best-known example
is the QCD axion, which solves the strong CP problem through the Peccei--Quinn
mechanism and has a mass fixed by its 
coupling~\cite{Peccei1977a,Peccei1977b,Weinberg1978,Wilczek1978,Kim1979,Shifman1980,Dine1981}. For
a generic ALP the mass $m_a$ and the couplings are independent parameters, and
ALPs have been discussed as dark-matter candidates~\cite{Duffy2009,ChadhaDay2022} and as
explanations of several experimental anomalies~\cite{Chang2021,Yuan2022,Liu2023,Cheung2024a}. Their
interactions with SM particles are described by an effective field theory (EFT)
whose leading operators have dimension five and are suppressed by
$1/f_a$~\cite{Brivio2017,Georgi1986}; operators of higher dimension are discussed in
Ref.~\cite{Bauer2019}. Depending on $m_a$ and on which couplings dominate, ALPs are
searched for in laboratory experiments~\cite{Sikivie1983}, in beam-dump
experiments~\cite{Riordan1987,Dobrich2019}, at lepton and hadron 
colliders~\cite{Bauer2019,Bauer2017,Cheung2023},
and through astrophysical and cosmological observations~\cite{CAST2017}.

For masses between a few GeV and the electroweak scale, colliders provide the
most direct 
probes~\cite{Bauer2017,Jaeckel2016,Brivio2017,Ebadi2019,dEnterria2021,Ren2021,
Cheung2024b,Bruggisser2024}. In this mass range the
ALP--photon coupling is constrained by light-by-light scattering in
ultraperipheral Pb+Pb collisions~\cite{CMS2019LbL,ATLAS:2020hii}, the
ALP--gluon coupling by searches for low-mass diphoton
resonances~\cite{ATLAS:2022abz,CMS:2024yhz}, and the
ALP--top coupling by top-quark measurements and by the couplings to gluons and
photons that it induces at one loop~\cite{Bonilla2021,Esser:2023fdo}.

We consider ALP masses of $25$, $50$ and $100$~GeV. There the decay
$a\to\gamma\gamma$ produces a narrow diphoton peak on a small, smooth
background, which both identifies the signal and fixes $m_a$ from the data.

In a given collider process several ALP operators usually contribute at the same
order in $1/f_a$. The amplitude is linear in each coupling, so the rate contains,
besides the squared terms, interference terms that are linear in each pair of
couplings. Only the interference terms depend on the relative signs of the
couplings, which the squared terms cannot determine, and neglecting them can
bias the couplings extracted from data. Most collider studies of ALPs
nevertheless consider one operator per process, and interference among
operators has so far been included mainly in global analyses~\cite{Bruggisser2024}.
In a previous study~\cite{Cheung2024c} we analyzed $pp\to tja$, which depends on the
ALP--top and ALP--$W$ couplings and on their interference. Here we add the
ALP--gluon coupling by studying
\begin{equation}
  pp \to t\bar b j a, \qquad a\to\gamma\gamma .
\end{equation}
Diagrams in which the ALP is emitted from the top quark, from the $W$ boson or
from a gluon lead to the same final state, so the amplitude depends on
$C_{a\phi}$, $C_{WW}$ and $C_{GG}$ at the same time, and the rate and every
kinematic distribution are sums of three squared and three interference
components. The process is therefore a test case for whether interference among
ALP operators can be separated and measured at the high-luminosity LHC
(HL-LHC). In contrast, $gg\to a$ depends only on $\CGG$, and $pp\to tja$ depends only on $\Caphi$ and $\CWW$~\cite{Cheung2024c}, so that $pp\to t\bar b ja$ gives access to all three operators at once.

The six components do not depend on the couplings, and they can be extracted
from simulations at a small set of coupling points. Solving this linear problem
bin by bin in histograms is the morphing method used in EFT analyses at the
LHC~\cite{ATLASmorphing2015}. It is simple, but each bin carries its own Monte
Carlo fluctuation and only one or two observables can be used at a time.
Machine-learning methods that estimate likelihood ratios with
classifiers~\cite{Cranmer:2015bka,Brehmer:2018kdj,Brehmer:2018eca}, in particular those that build the polynomial
dependence of EFT predictions on the couplings into the
estimator~\cite{Brehmer2020MadMiner,Chen2021}, instead use the full
information of each event. We follow this idea with a multi-class
gradient-boosted classifier trained to tell the simulated coupling points
apart. Its outputs give every event a weight for each of the six components, so
that templates of any observable, and of the total rate, can be built without a
binning chosen in advance. We compare this method with the bin-by-bin method in
leave-one-out closure tests. We also compare a binary classifier with a
cut-based selection, and we estimate the 95\% C.L.\ allowed region in the
$(C_{a\phi},C_{GG})$ plane from Asimov data for an integrated luminosity of
$3000~\mathrm{fb}^{-1}$.

Our main findings are the following. The classifier templates agree with the
histogram templates and have about half of their statistical errors; at
$m_a=50$~GeV the mean $\chi^2/\mathrm{ndf}$ of the closure tests is $1.00$ for
the histogram templates and $1.21$ for the classifier templates. A boosted
decision tree gives a higher Asimov significance than the cut-based selection at
all fifteen coupling points and all three masses, by $10\%$ to $34\%$. Compared
with a rate-only measurement, the shape information reduces the allowed area by
up to $34\%$ at $m_a=50$~GeV and $55\%$ at $100$~GeV, but only by up to $8\%$ at
$25$~GeV, where the photon isolation removes most of the signal. The
interference terms that involve the top coupling are, however, small compared
with the squared terms. At the expected HL-LHC precision they change the
best-fit point but not the size of the allowed region, and they are not large
enough to determine the sign of $C_{a\phi}$ relative to $C_{WW}$.  

We emphasize that we focus on illustrating the methodology of 
extracting the cross-section components, using the benchmark points of 
Section~\ref{sec:results} with $f_a=10$~TeV as a reference value.

Nevertheless, in Section~\ref{sec:limits} we compare this reference value
with the existing limits on the ALP couplings to photons, 
gluons and top quarks. We express the limits in terms of 
$g_{a\gamma\gamma}=4/f_a$ for $C_{WW}=C_{BB}=1$, and we show them as 
a function of $m_a$ together with the benchmarks and with the 95\% C.L. 
reach of our fit. We find that the photon limit~\cite{ATLAS:2020hii} excludes the benchmarks with $C_{GG}=0$ and $f_a=10$~TeV at all three masses, and that the 
gluon-fusion diphoton limits~\cite{ATLAS:2022abz,CMS:2024yhz} 
are stronger than the photon limit for $C_{GG}=1$. We therefore rescale 
the excluded benchmarks to the smallest $f_a$ allowed by all the limits, 
and we state where the fit still excludes part of the $(C_{GG},C_{a\phi})$ 
plane for the rescaled values.

The paper is organized as follows. In Section~\ref{sec:theory} we present the
effective interactions of the ALP and its decay widths. Section~\ref{sec:amplitudes}
sets up the decomposition of the rate into squared and interference components,
and Section~\ref{sec:setup} describes the simulation of the signal and the
backgrounds and the event selection. In Section~\ref{sec:methods} we describe
the histogram and the classifier methods for extracting the components and the
binary classifier used for the event selection. Section~\ref{sec:results} gives
the results for $m_a=50$~GeV, including the closure tests and the allowed
regions, followed by those for $m_a=25$ and $100$~GeV. In Section~\ref{sec:limits} we compare the benchmarks with the existing limits and rescale the excluded ones. We conclude in
Section~\ref{sec:conclusion}.
\section{Theoretical setup}
\label{sec:theory}

An axion-like particle (ALP) $a$ is a pseudoscalar that can arise as a pseudo-Goldstone boson and interact with fermions through derivative couplings and with gauge bosons through $CP$-odd couplings to their field-strength tensors. We describe them with a dimension-five effective field theory (EFT). The effective Lagrangian follows the framework of Refs.~\cite{Brivio2017,Georgi1986,Ren2021,Cheung2023,Cheung2024c,Ai2025,Cheung2025,Cheung2024b,Cheung2024a}, extended here to include the gluon operator.

At dimension five, the relevant interactions can be written as
\begin{equation}
  \mathcal{L}=\mathcal{L}_f+\mathcal{L}_g+\mathcal{L}_{BB}+\mathcal{L}_{WW},
  \label{eq:alp_lagrangian_general}
\end{equation}
where
\begin{align}
  \mathcal{L}_f &=
  \Caphi\,\frac{\partial_\mu a}{2\fa}\,
  \bar{t}\gamma^\mu\gamma_5 t,\\
  \mathcal{L}_g &=
  -\CGG\,\frac{a}{\fa}\,
  G^c_{\mu\nu}\widetilde{G}^{c\,\mu\nu},\\
  \mathcal{L}_{BB} &=
  -\CBB\,\frac{a}{\fa}\,
  B_{\mu\nu}\widetilde{B}^{\mu\nu},\\
  \mathcal{L}_{WW} &=
  -\CWW\,\frac{a}{\fa}\,
  W^i_{\mu\nu}\widetilde{W}^{i\,\mu\nu}.
\end{align}
Here, $\fa$ is the ALP decay constant, while $W^i_{\mu\nu}$, $B_{\mu\nu}$ and $G^c_{\mu\nu}$ are the field-strength tensors associated with the $SU(2)_L$, $U(1)_Y$ and $SU(3)_c$ gauge groups, respectively. The indices $i=1,2,3$ and $c=1,\ldots,8$ label the $SU(2)_L$ and colour components, respectively, and the tilde denotes the dual field-strength tensor. The coefficients $\CWW$, $\CBB$ and $\CGG$ parameterise the ALP interactions with the electroweak gauge bosons and gluons.

In general, the fermionic interactions of an ALP can involve non-trivial flavour structures, including derivative couplings between different fermion generations. In this study, we neglect flavour-changing interactions and focus on the derivative ALP--top-quark operator, following the framework of Ref.~\cite{Cheung2024c}. Using the top-quark equation of motion, this interaction can equivalently be expressed as
\begin{equation}
  \mathcal{L}_{att}
  =-i\,\Caphi\,\frac{m_t a}{\fa}\,
  \bar{t}\gamma_5 t.
  \label{eq:alp_top_pseudoscalar}
\end{equation}
This is a pseudoscalar coupling of the ALP to the top quark.

After electroweak symmetry breaking, the neutral gauge fields are rotated into the physical photon and $Z$-boson fields according to
\begin{equation}
  \begin{pmatrix}
  W^3_\mu\\
  B_\mu
  \end{pmatrix}
  =
  \begin{pmatrix}
  c_w & s_w\\
  -s_w & c_w
  \end{pmatrix}
  \begin{pmatrix}
  Z_\mu\\
  A_\mu
  \end{pmatrix},
  \label{eq:ew_rotation}
\end{equation}
where $s_w=\sin\theta_w$ and $c_w=\cos\theta_w$ are the sine and cosine of the Weinberg angle. Applying this rotation to the electroweak gauge operators gives the ALP interactions with the physical gauge bosons. We write these interactions as
\begin{equation}
  \mathcal{L}\supset
  -\frac14\,a\Big(
  g_{a\gamma\gamma}F_{\mu\nu}\widetilde{F}^{\mu\nu}
  +g_{a\gamma Z}F_{\mu\nu}\widetilde{Z}^{\mu\nu}
  +g_{aZZ}Z_{\mu\nu}\widetilde{Z}^{\mu\nu}
  +g_{aWW}W^+_{\mu\nu}\widetilde{W}^{-\mu\nu}
  +g_{agg}G^c_{\mu\nu}\widetilde{G}^{c\,\mu\nu}
  \Big),
  \label{eq:alp_physical_gauge}
\end{equation}
where $F_{\mu\nu}$ and $Z_{\mu\nu}$ denote the photon and $Z$-boson field-strength tensors, respectively, and $W^\pm_{\mu\nu}$ are the charged $W$-boson field strengths. The corresponding dimensionful effective couplings are
\begin{align}
  g_{a\gamma\gamma}
  &=\frac{4}{\fa}
  \big(\CBB c_w^2+\CWW s_w^2\big), &
  g_{aWW}
  &=\frac{4}{\fa}\,\CWW, &
  g_{agg}
  &=\frac{4}{\fa}\,\CGG,\\
  g_{aZZ}
  &=\frac{4}{\fa}
  \big(\CBB s_w^2+\CWW c_w^2\big), &
  g_{a\gamma Z}
  &=\frac{8}{\fa}\,s_wc_w
  \big(\CWW-\CBB\big).
  \label{eq:alp_effective_couplings}
\end{align}
These effective couplings are related through the underlying electroweak gauge operators and are therefore not independent parameters. In particular, once $\CWW$ and $\CBB$ are specified, the couplings to $\gamma\gamma$, $ZZ$, $Z\gamma$ and $W^+W^-$ are fixed. The gluon coupling is controlled separately by $\CGG$.

Throughout the analysis, we fix $\CWW=\CBB=1$ and consider the benchmark ALP mass $\ma=50\GeV$, 
which is later extended to $\ma=25$ and $100\GeV$.
The parameters of interest are then $\Caphi$, $\CGG$ and $\fa$. Since $\fa$ provides an overall inverse scaling of the interaction strengths, we treat it as fixed and investigate how well $\Caphi$ and $\CGG$ can be determined for a given value of $\fa$.

\subsection{ALP decays}
\label{sec:decays}

The ALP can decay into pairs of gauge bosons through the effective gauge operators and into fermion pairs through its fermionic interactions. The partial widths for the relevant decay channels are
\begin{align}
  \Gamma(a\to\gamma\gamma)
  &=\frac{\ma^3}{4\pi\fa^2}
  \big(\CBB c_w^2+\CWW s_w^2\big)^2,
  \label{eq:Gaa}\\[2pt]
  \Gamma(a\to gg)
  &=\frac{2\,\CGG^2\,\ma^3}{\pi\fa^2},
  \label{eq:Ggg}\\[2pt]
  \Gamma(a\to Z\gamma)
  &=\frac{2\,s_w^2c_w^2\big(\CWW-\CBB\big)^2}{\pi\fa^2}
  \frac{(\ma^2-m_Z^2)^3}{\ma^3}
  \,\Theta(\ma-m_Z),
  \label{eq:GZa}\\[2pt]
  \Gamma(a\to ZZ)
  &=\frac{\ma^3}{4\pi\fa^2}
  \big(\CWW c_w^2+\CBB s_w^2\big)^2
  \Big(1-\frac{4m_Z^2}{\ma^2}\Big)^{3/2}
  \Theta(\ma-2m_Z),
  \label{eq:GZZ}\\[2pt]
  \Gamma(a\to W^+W^-)
  &=\frac{\CWW^2\,\ma^3}{2\pi\fa^2}
  \Big(1-\frac{4m_W^2}{\ma^2}\Big)^{3/2}
  \Theta(\ma-2m_W),
  \label{eq:GWW}\\[2pt]
  \Gamma(a\to f\bar f)
  &=\frac{N_c^f\,\Caphi^2\,m_f^2\,\ma}{8\pi\fa^2}
  \sqrt{1-\frac{4m_f^2}{\ma^2}}
  \,\Theta(\ma-2m_f).
  \label{eq:Gff}
\end{align}
Here, $m_Z$, $m_W$ and $m_f$ denote the masses of the $Z$ boson, $W$ boson and fermion $f$, respectively. 
The colour factor is $N_c^f=3$ for quarks and $N_c^f=1$ for leptons, 
while $\Theta$ is the step function that enforces the kinematic threshold for each decay channel.
Here we ignore the small effect due to offshellness of the $W$ and $Z$ bosons, for which the effect on 
the diphoton branching ratio of the ALP is negligible.

In Eq.~\eqref{eq:Gff} the ALP couples to every fermion $f=e,\mu,\tau,u,d,s,c,b,t$ with a strength proportional to $m_f$. The total width is the sum of the partial widths over all channels that are kinematically open:
\begin{multline}
  \Gamma_a=
  \Gamma(a\to\gamma\gamma)
  +\Gamma(a\to gg)
  +\Gamma(a\to Z\gamma)
  +\Gamma(a\to ZZ)\\
  +\Gamma(a\to W^+W^-)
  +\sum_f\Gamma(a\to f\bar f).
  \label{eq:width}
\end{multline}
The diphoton branching ratio is
\begin{equation}
  \mathrm{BR}(a\to\gamma\gamma)
  =\frac{\Gamma(a\to\gamma\gamma)}{\Gamma_a}.
  \label{eq:BR}
\end{equation}
All partial widths scale as $1/\fa^2$, so $\mathrm{BR}(a\to\gamma\gamma)$ does not depend on $\fa$ at fixed couplings.
\section{Squared amplitudes and interference terms in \texorpdfstring{$pp\to t\bar{b}ja$, $a\to\gamma\gamma$}{pp to t b j a, a to gamma gamma}}
\label{sec:amplitudes}

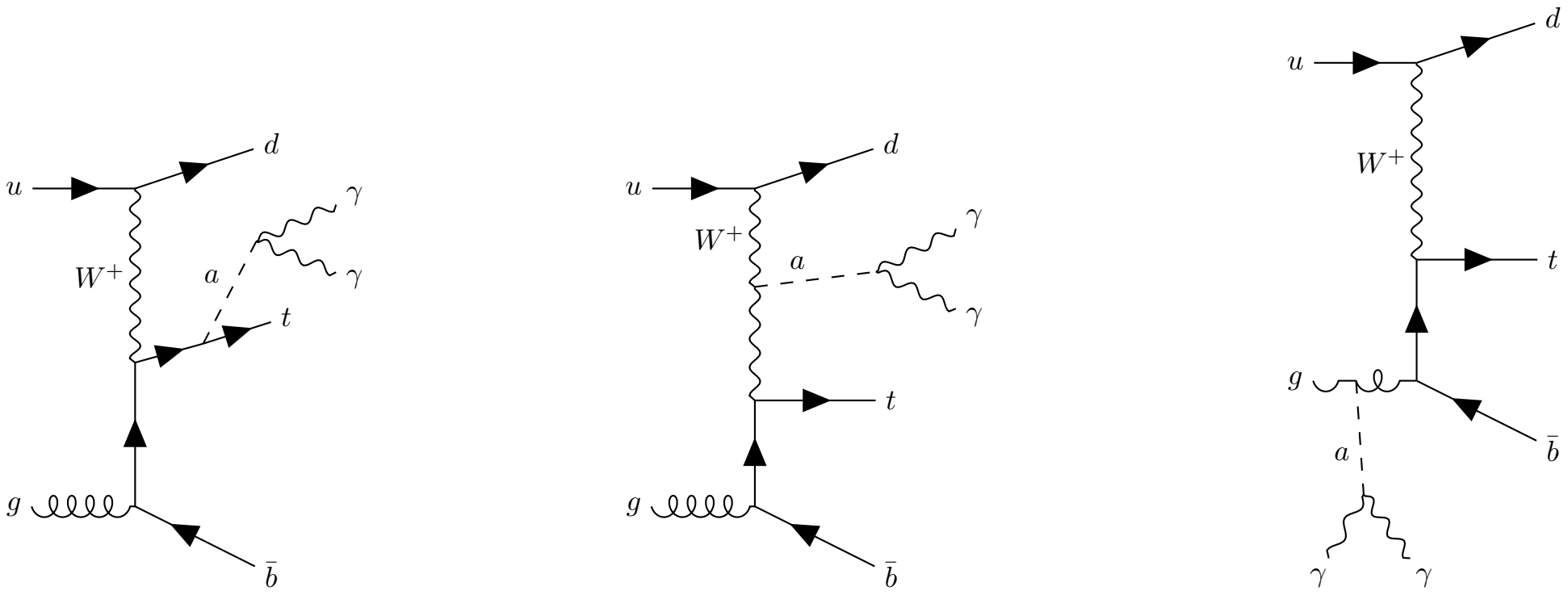
\begin{figure}[t]
\centering
\begin{minipage}[b]{0.32\textwidth}\centering
\begin{tikzpicture}[scale=0.62, transform shape]
\begin{feynman}
 \vertex (u)  at (0,4.2) {$u$};
 \vertex (vq) at (1.6,4.2);
 \vertex (d)  at (3.4,4.8) {$d$};
 \vertex (vW) at (1.6,1.9);
 \vertex (g)  at (0,0) {$g$};
 \vertex (vg) at (1.6,0);
 \vertex (bb) at (3.4,-0.9) {$\bar b$};
 \vertex (vt) at (2.5,2.15);
 \vertex (t)  at (3.6,2.5) {$t$};
 \vertex (va) at (3.2,3.5);
 \vertex (g1) at (4.5,4.1) {$\gamma$};
 \vertex (g2) at (4.5,3.0) {$\gamma$};
 \diagram*{
  (u) -- [fermion] (vq) -- [fermion] (d),
  (vq) -- [boson, edge label'=$W^+$] (vW),
  (g) -- [gluon] (vg),
  (vg) -- [anti fermion] (bb),
  (vg) -- [fermion] (vW),
  (vW) -- [fermion] (vt) -- [fermion] (t),
  (vt) -- [scalar, edge label=$a$] (va),
  (va) -- [photon] (g1),
  (va) -- [photon] (g2),
 };
\end{feynman}
\end{tikzpicture}\\[2pt] (a) $\propto\Caphi$
\end{minipage}
\hfill
\begin{minipage}[b]{0.32\textwidth}\centering
\begin{tikzpicture}[scale=0.62, transform shape]
\begin{feynman}
 \vertex (u)  at (0,4.2) {$u$};
 \vertex (vq) at (1.6,4.2);
 \vertex (d)  at (3.4,4.8) {$d$};
 \vertex (vWa) at (1.6,2.9);
 \vertex (vW) at (1.6,1.4);
 \vertex (g)  at (0,0) {$g$};
 \vertex (vg) at (1.6,0);
 \vertex (bb) at (3.4,-0.9) {$\bar b$};
 \vertex (t)  at (3.4,1.4) {$t$};
 \vertex (va) at (3.2,3.1);
 \vertex (g1) at (4.5,3.8) {$\gamma$};
 \vertex (g2) at (4.5,2.5) {$\gamma$};
 \diagram*{
  (u) -- [fermion] (vq) -- [fermion] (d),
  (vq) -- [boson, edge label'=$W^+$] (vWa) -- [boson] (vW),
  (g) -- [gluon] (vg),
  (vg) -- [anti fermion] (bb),
  (vg) -- [fermion] (vW),
  (vW) -- [fermion] (t),
  (vWa) -- [scalar, edge label=$a$] (va),
  (va) -- [photon] (g1),
  (va) -- [photon] (g2),
 };
\end{feynman}
\end{tikzpicture}\\[2pt] (b) $\propto\CWW$
\end{minipage}
\hfill
\begin{minipage}[b]{0.32\textwidth}\centering
\begin{tikzpicture}[scale=0.62, transform shape]
\begin{feynman}
 \vertex (u)  at (0,4.2) {$u$};
 \vertex (vq) at (1.6,4.2);
 \vertex (d)  at (3.4,4.8) {$d$};
 \vertex (vW) at (1.6,1.6);
 \vertex (g)  at (0,0) {$g$};
 \vertex (vga) at (0.8,0);
 \vertex (vg) at (1.6,0);
 \vertex (bb) at (3.4,-0.9) {$\bar b$};
 \vertex (t)  at (3.4,1.6) {$t$};
 \vertex (va) at (0.9,-1.5);
 \vertex (g1) at (0.3,-2.6) {$\gamma$};
 \vertex (g2) at (1.7,-2.6) {$\gamma$};
 \diagram*{
  (u) -- [fermion] (vq) -- [fermion] (d),
  (vq) -- [boson, edge label'=$W^+$] (vW),
  (g) -- [gluon] (vga) -- [gluon] (vg),
  (vg) -- [anti fermion] (bb),
  (vg) -- [fermion] (vW),
  (vW) -- [fermion] (t),
  (vga) -- [scalar, edge label'=$a$] (va),
  (va) -- [photon] (g1),
  (va) -- [photon] (g2),
 };
\end{feynman}
\end{tikzpicture}\\[2pt] (c) $\propto\CGG$
\end{minipage}
\caption{Representative diagrams for $pp\to t\bar{b}ja$ with $a\to\gamma\gamma$, shown for the partonic process $ug\to d\,t\,\bar{b}\,a$. The ALP is radiated (a) from the top quark through $\Caphi$, (b) from the $W$ boson through $\CWW$ and (c) from the gluon through $\CGG$. The top quark decays as $t\to b\ell\nu$ in the simulation and the decay is not drawn. Diagrams with other initial states and with the ALP emitted from other lines exist and are included in the event generation.}
\label{fig:feynman}
\end{figure}

At leading order in $1/\fa$ every diagram of $pp\to t\bar{b}ja$ contains exactly one ALP vertex. For a fixed ALP mass the amplitude is then a sum of three pieces, one for each coupling,
\begin{equation}
  \mathcal{M}=\Caphi\,\mathcal{M}_t+\CWW\,\mathcal{M}_W+\CGG\,\mathcal{M}_G .
  \label{eq:amp}
\end{equation}
Here $\mathcal{M}_t$ collects the diagrams in which the ALP is radiated from the top quark, 
$\mathcal{M}_W$ those in which it is attached to a $W$ boson and $\mathcal{M}_G$ those in which 
it is emitted from a gluon line. Figure~\ref{fig:feynman} shows one diagram of each kind for 
the partonic process $ug\to d\,t\,\bar{b}\,a$. The three pieces belong to the same
gauge-invariant set and lead to the same final state, and thus they interfere with one another.
We deliberately factor out the couplings $C_{a\phi}$, $C_{WW}$, and $C_{GG}$ such
that the $\mathcal{M}_i$'s do not depend on the couplings, but 
only on the kinematics and are proportional to $1/\fa$. The decay $a\to\gamma\gamma$ is treated in the narrow-width approximation, so it enters only through the branching ratio of Eq.~\eqref{eq:BR} and not through the $\mathcal{M}_i$.

Squaring Eq.~\eqref{eq:amp} gives
\begin{multline}
  |\mathcal{M}|^2=\Caphi^2|\mathcal{M}_t|^2+\CWW^2|\mathcal{M}_W|^2+\CGG^2|\mathcal{M}_G|^2\\
  +2\Caphi\CWW\,\mathrm{Re}\big(\mathcal{M}_t\mathcal{M}_W^*\big)+2\Caphi\CGG\,\mathrm{Re}\big(\mathcal{M}_t\mathcal{M}_G^*\big)+2\CWW\CGG\,\mathrm{Re}\big(\mathcal{M}_W\mathcal{M}_G^*\big),
  \label{eq:sqamp}
\end{multline}
where we have three squared terms and three interference terms. 
After integrating over the phase space with the experimental cuts, 
the production cross section of any observable bin takes the form
\begin{equation}
  \sigma_{\rm prod}(\theta)=\sum_{k=1}^{6}c_k(\theta)\,\sigma_k ,\qquad
  c(\theta)=\big(\Caphi^2,\ \CWW^2,\ \CGG^2,\ \Caphi\CWW,\ \Caphi\CGG,\ \CWW\CGG\big),
  \label{eq:decomp}
\end{equation}
where $\theta=(\Caphi,\CWW,\CGG)$. The six coefficients $\sigma_k$ 
do not depend on the couplings. The interference coefficients 
$\sigma_4$, $\sigma_5$ and $\sigma_6$ absorb the factor two of 
Eq.~\eqref{eq:sqamp}, and they can take on either sign. 
The same decomposition holds for each bin of every distribution, 
because the cuts act on the final-state momenta and not on the couplings. 
With $\CWW=1$, as used in the rest of the paper, the coefficient vector 
is $c=(\Caphi^2,1,\CGG^2,\Caphi,\Caphi\CGG,\CGG)$.Since $\CBB=1$ is also fixed, the contribution of $\CBB$ through the photon and $Z$ lines is included in $\sigma_2$.

The observed rate in the diphoton channel is the production rate
multiplied by the branching ratio of Eq.~\eqref{eq:BR},
\begin{equation}
  \mu(\theta,\fa)=\mathrm{BR}(a\to\gamma\gamma)\,\Big(\frac{10\TeV}{\fa}\Big)^2\sum_{k}c_k(\theta)\,T_k ,
  \label{eq:mu}
\end{equation}
where $T_k$ is the number of events of component $k$ at $\fa=10\TeV$ and the luminosity of the analysis. All $\sigma_k$ scale as $1/\fa^2$, which gives the factor in front of the sum.

Eq.~\eqref{eq:decomp} defines an inversion problem. A set of $N$ simulated coupling points $\theta_i$ provides $N$ measurements $\Sigma_i=\sum_k A_{ik}\sigma_k$ with the design matrix $A_{ik}=c_k(\theta_i)$, in the total rate and in every bin of every distribution. If $A$ has rank six, the six components follow from a linear inversion. Our grid has $N=15$ points, $\CGG\in\{-1,0,1\}$ and $\Caphi\in\{-10,-3,0,3,10\}$, and the rank of $A$ is six. Section~\ref{sec:histogram} solves the inversion bin by bin in histograms, and Section~\ref{sec:classifiers} does it event by event with a classifier. Once the six components are known, they give the expected yield in every bin for any $(\Caphi,\CGG)$, and Section~\ref{sec:results} uses this to estimate the allowed parameter region.
\section{Experimental setup and simulations}
\label{sec:setup}

We consider proton-proton collisions at $\sqrt{s}=14\TeV$, and an integrated luminosity of $\Lint=3000\ifb$. The final state of the signal contains two photons from the ALP decay, one charged lepton and missing transverse momentum from the leptonic top decay, a $b$-jet and at least one more jet.

\subsection{Signal}
\label{sec:signal}

Signal events are generated with \texttt{MadGraph5\_aMC@NLO}~\cite{Alwall:2014hca}, version 2.7.3, using a UFO implementation of the ALP Lagrangian. We use the UFO file\footnote{The model file is available for download at \url{https://feynrules.irmp.ucl.ac.be/wiki/ALPsEFT}}~\cite{Brivio2017}, as detailed in the effective Lagrangian presented in Eq.~(\ref{eq:alp_physical_gauge}).  
The process is $pp\to t\bar{b}j\,a$ with $a\to\gamma\gamma$ and $t\to b\ell^{+}\nu_\ell$, where $\ell=e,\mu$, together with its charge conjugate $pp\to\bar{t}b\,j\,a$ with $\bar{t}\to\bar{b}\ell^{-}\bar\nu_\ell$. Here $j$ stands for a gluon or a light quark, $j\in\{g,u,c,d,s,\bar u,\bar c,\bar d,\bar s\}$, and the same set defines the proton. The ALP parameters are set in the param card to $\fa=1\TeV$, $\ma=50\GeV$ and $\CWW=\CBB=1$, with $\CGG$ and $\Caphi$ taken from the grid above, and the ALP width is computed automatically by \texttt{MadGraph}.
 
Generator-level cuts are applied to the decay products as well as to the production process. They are set $5\GeV$ below the thresholds of the analysis of Section~\ref{sec:selection}, so that the selection after detector simulation, and not the generator edge, fixes the acceptance. The cuts are
\begin{equation}
  \pT^{\ell,b,j}>20\GeV,\qquad \pT^{\gamma}>15\GeV,\qquad |\eta^{\ell,b,j,\gamma}|<2.5 ,
\end{equation}
and the angular separations satisfy $\Delta R_{\gamma\gamma}>0.2$, and $\Delta R>0.3$ for each of the pairs $\gamma b$, $\gamma j$, $\gamma\ell$, $bj$, $b\ell$ and $j\ell$. Parton showering and hadronisation are done with \texttt{Pythia~8}~\cite{Sjostrand:2014zea}, and the detector response is simulated with \texttt{Delphes~3}~\cite{deFavereau:2013fsa} incorporating the \texttt{ATLAS\_card.dat} for accuracy and consistency. Jets are clustered with the anti-$k_t$ algorithm~\cite{Cacciari:2008gp} as implemented in \texttt{FastJet}~\cite{Cacciari:2011ma}, with a jet radius of $0.4$.

The ALP mass is $\ma=50\GeV$ and $\CWW=\CBB=1$ in all runs. The couplings $\Caphi$ and $\CGG$ are varied on the grid
\begin{equation}
  \CGG\in\{-1,0,1\},\qquad \Caphi\in\{-10,-3,0,3,10\},
\end{equation}
which gives 15 coupling points. Each point is simulated with $5\times10^{4}$ events at $\fa=1\TeV$, as set in the param card. The cross sections reported by \texttt{MadGraph} for these runs are shown in Figure~\ref{fig:xsec}. They include the branching ratio of Eq.~\eqref{eq:BR} and they are given in fb without any selection applied. The largest value, $5.81$~fb, is obtained for $(\CGG,\Caphi)=(0,10)$ and the smallest, $0.43$~fb, for $(-1,0)$.

\begin{figure}[t]
  \centering
  \includegraphics[width=\textwidth]{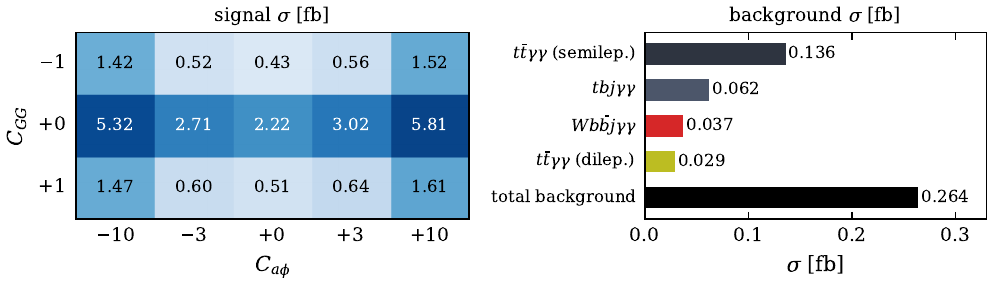}
  \caption{Total cross sections at $\fa=1\TeV$ and $\ma=50\GeV$. Left: signal for the 15 coupling points, in fb, as given by \texttt{MadGraph}. The cross sections include the branching ratio $a\to\gamma\gamma$. Right: the four background processes and their sum. No fiducial cuts are applied.}
  \label{fig:xsec}
\end{figure}

Each simulated event carries a weight such that the weights of a sample add up to its expected number of events. For a signal sample at decay constant $\fa$ the weight is
\begin{equation}
  w=\sigma\,\Lint\,\Big(\frac{1\TeV}{\fa}\Big)^2\frac{1}{N_{\rm gen}},
  \label{eq:weight}
\end{equation}
with $\sigma$ the cross section of the run and $N_{\rm gen}$ the number of generated events, and similarly for the background without the $\fa$ factor. We use $\fa=10\TeV$ for the event numbers of Section~\ref{sec:results} unless stated otherwise. The production weight is $w_p=w\,\Gamma_a/\Gamma(a\to\gamma\gamma)$, which removes the branching ratio of the individual run and is the weight used when the six components are extracted. We checked for every sample that the weights add up to $\sigma\,\Lint$ times the rescaling factor.

\subsection{Backgrounds}
\label{sec:background}

We include four Standard Model processes with a genuine photon pair and the same final-state particles as the signal:
\begin{itemize}
  \item $pp\to t\bar{t}\gamma\gamma$ with one leptonic top decay (semileptonic), $\sigma=1.358\times10^{-4}$~pb,
  \item $pp\to tbj\gamma\gamma$, $\sigma=6.232\times10^{-5}$~pb,
  \item $pp\to Wb\bar{b}j\gamma\gamma$, $\sigma=3.697\times10^{-5}$~pb,
  \item $pp\to t\bar{t}\gamma\gamma$ with two leptonic top decays (dileptonic), $\sigma=2.890\times10^{-5}$~pb.
\end{itemize}
The sum is $2.640\times10^{-4}$ pb, or $0.264$ fb. Each sample has $10^{5}$ events and was generated with the requirement $40<\mgg<60\GeV$ on the diphoton mass. The background samples are therefore valid for an ALP mass near $50\GeV$ only. A new background sample is needed for each other ALP mass, as discussed in Section~\ref{sec:results}.

\subsection{Object definition and event selection}
\label{sec:selection}

Photons, leptons and jets are required to be in the central detector region, $|\eta|<2.5$. The transverse momentum thresholds are $\pT>20\GeV$ for photons and $\pT>25\GeV$ for electrons, muons and jets. An event is kept if it has at least two photons, exactly one lepton ($e$ or $\mu$), at least two jets and at least one $b$-tagged jet. The $b$-jet is the leading $b$-tagged jet and the light jet $j$ is the leading remaining jet. The ALP candidate is built from the two leading photons.

The diphoton mass window is applied last, so that every distribution can be inspected before and after it. We use two versions. For the machine-learning steps and for the template fit we select $|\mgg-50|<3\GeV$, with no further requirement. For the cut-and-count reference we use the tighter window $|\mgg-50|<2\GeV$ together with $\dR_{\gamma\gamma}<1$. The cut values come from a scan over the window, $\dR_{\gamma\gamma}$ and $\pT^{\gamma\gamma}$ in which the Asimov significance of the benchmark point $(\CGG,\Caphi)=(0,10)$ was maximised, subject to at least $30$ background Monte Carlo events after the cuts. Once $\dR_{\gamma\gamma}<1$ and the mass window are imposed, a requirement $\pT^{\gamma\gamma}>80\GeV$ removes nothing, as the cut flow in Table~\ref{tab:cutflow} shows, because $\pT^{\gamma\gamma}\gtrsim 2\mgg/\dR_{\gamma\gamma}$ for two nearly collinear photons. The comparison with the BDT in Section~\ref{sec:results} uses $\pT^{\gamma\gamma}>100\GeV$, which does remove a few events.

The following 19 variables are stored for every selected event: the transverse momentum and pseudorapidity of the two photons, $\mgg$, $\pT^{\gamma\gamma}$ and $\dR_{\gamma\gamma}$, the transverse momentum and pseudorapidity of the lepton, of the $b$-jet and of the light jet, the invariant mass $m_{b\ell}$ of the $b$-jet and the lepton, the angular distances $\dR_{b\ell}$, $\dR_{bj}$ and $\dR_{\ell\gamma}^{\min}$ (the smaller of the two lepton-photon distances), the missing transverse momentum $E_T^{\rm miss}$ and the scalar sum $H_T$ of the transverse momenta of the selected jets.

Figure~\ref{fig:dist} compares the shapes of three of these variables for the signal and for the four backgrounds. All histograms are normalised to unit area, with each Monte Carlo event counting once, so the figure shows shapes only. The signal is harder in $\pT^{\gamma\gamma}$ than the background and its photons are closer together in $\dR_{\gamma\gamma}$. The $\mgg$ distribution of the signal peaks at $50\GeV$ while the background is flat in the window. The curves for $\Caphi=-10$ and $\Caphi=+10$ are close to each other for each $\CGG$, while $\Caphi=0$ differs from them in $\pT^{\gamma\gamma}$ and $\dR_{\gamma\gamma}$.

\begin{figure}[t]
  \centering
  \includegraphics[width=0.9\textwidth]{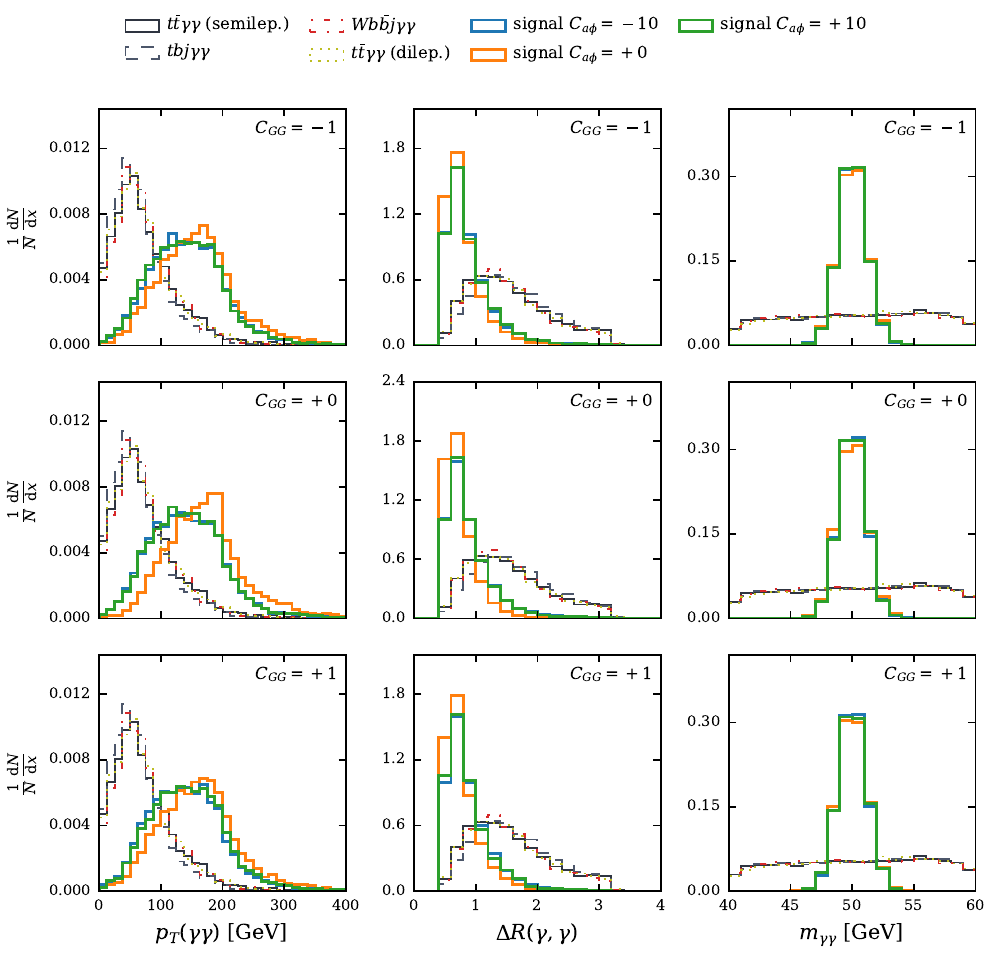}
  \caption{Normalised distributions of $\pT^{\gamma\gamma}$, $\dR_{\gamma\gamma}$ and $\mgg$ for the signal ($m_a=50$ GeV) with $\Caphi=-10,0,10$ (coloured) and for the four background processes (lines in black, dark blue-grey, red and yellow). The rows correspond to $\CGG=-1,0,1$. All histograms have unit area and no cross-section weights are applied. The variables $\pT^{\gamma\gamma}$ and $\dR_{\gamma\gamma}$ are shown after the preselection and the window $45<\mgg<55\GeV$, which is wider than the analysis window, while $\mgg$ is shown before the window.}
  \label{fig:dist}
\end{figure}
\section{Machine-learning and histogram methods for extracting the components}
\label{sec:methods}

\subsection{Machine learning}
\label{sec:ml}

Two classifiers are used. A binary classifier, trained in this section, separates signal from background and is compared with ordinary cuts. A multi-class classifier, described in Section~\ref{sec:classifiers}, extracts the six components of Eq.~\eqref{eq:decomp} from the simulated samples. Both use histogram-based gradient-boosted decision trees~\cite{Friedman:2001wbq}, in the implementation \texttt{HistGradient\-Boosting\-Classifier} of \texttt{scikit-learn}~\cite{JMLR:v12:pedregosa11a}. We call the binary classifier the BDT.

\subsubsection{Training sample and settings}
\label{sec:bdt_training}

The input of the BDT is the set of 19 variables of Section~\ref{sec:selection}, including $\mgg$. The sample is the union of the 15 signal points, labelled as signal, and the four backgrounds, labelled as background, after the preselection and the window $|\mgg-50|<3\GeV$. No requirement on $\dR_{\gamma\gamma}$ or $\pT^{\gamma\gamma}$ is imposed. This leaves $128\,497$ events, which are split in two halves of $64\,248$ (training) and $64\,249$ (test), stratified by sample so that every signal point and every background appears in both halves.

The training weights are chosen so that the signal is not dominated by the points with a large cross section. Each signal point carries the same total weight, the backgrounds keep their physical weights, and the two classes are normalised to the same total. The classifier has at most $500$ boosting iterations with a learning rate of $0.05$ and a maximum tree depth of $5$. A fifth of the training events is used as an internal validation set and the training stops when the validation loss has not improved for $30$ iterations, which happened after $280$ trees. The area under the ROC curve (AUC), computed with the same weights, is $0.955$ on the training half and $0.917$ on the test half. Figure~\ref{fig:bdt_roc} shows the ROC curve of the test half and the distribution of the BDT score. The difference of $0.04$ between the two is small, and we use the test half for all results below. If only events with $\dR_{\gamma\gamma}<1$ are kept, the test AUC falls to $0.837$, as expected once a cut has been placed on one of the most discriminating inputs.

\begin{figure}[t]
  \centering
  \includegraphics[width=0.85\textwidth]{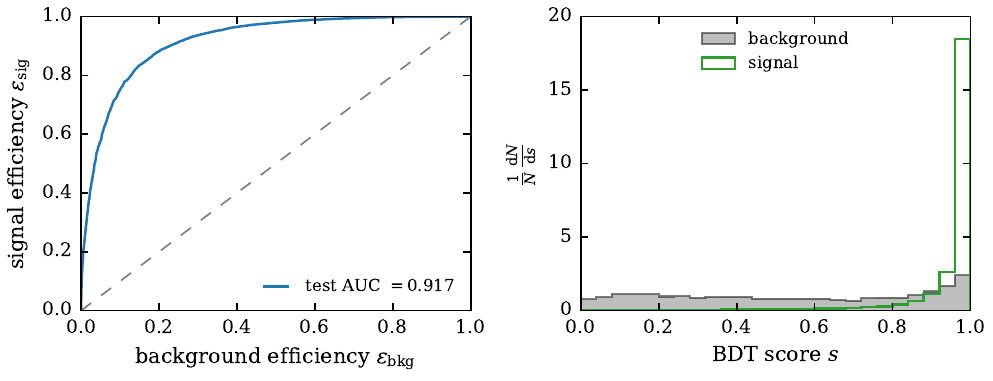}
  \caption{Left: ROC curve of the BDT on the test sample. Right: distribution of the BDT score $s$ for signal and background. Each test Monte Carlo event counts once and both histograms have unit area, so the figure shows shapes and not the physical mixture. The ROC curve uses the training weights described in the text.}
  \label{fig:bdt_roc}
\end{figure}

\subsubsection{Importance of the input variables}
\label{sec:bdt_importance}

To see which variables the BDT relies on, we shuffle one variable at a time in the test half and measure the drop of the AUC. Each variable is shuffled ten times. The result is in Figure~\ref{fig:bdt_importance}. The largest drop, about $0.12$, comes from $\dR_{\gamma\gamma}$, followed by $\mgg$ with a drop of about $0.04$ and by $\eta(j)$. All other variables contribute less than about $0.01$ each. This matches the shapes in Figure~\ref{fig:dist}, where $\dR_{\gamma\gamma}$ and $\mgg$ separate signal from background visibly.

\subsubsection{Working point}
\label{sec:bdt_wp}

The selection is a threshold $t$ on the score. We choose $t$ for the benchmark point $(\CGG,\Caphi)=(0,10)$ by scanning $t$ and maximising the Asimov \cite{Cowan:2010js}
\begin{equation}
  \Zas=\sqrt{2\Big[(S+B)\ln\Big(1+\frac{S}{B}\Big)-S\Big]},
  \label{eq:asimov}
\end{equation}
which is the median significance of a counting experiment with $S$ signal and $B$ background events~\cite{Cowan:2010js}. Only thresholds that leave at least ten background Monte Carlo events are considered, so that the choice does not follow a statistical fluctuation of an empty tail. The event numbers use the weights of Eq.~\eqref{eq:weight} with $\fa=10\TeV$, multiplied by two since the test half has half of the events. The scan is shown in Figure~\ref{fig:bdt_scan}. The maximum is at $t=0.966$ with $S=21.0$, $B=2.0$ (from $514$ background Monte Carlo events) and $\Zas=8.34$. The same threshold is then used at all 15 coupling points.

\begin{figure}[t]
  \centering
  \begin{minipage}[t]{0.48\textwidth}\centering
    \includegraphics[width=\textwidth]{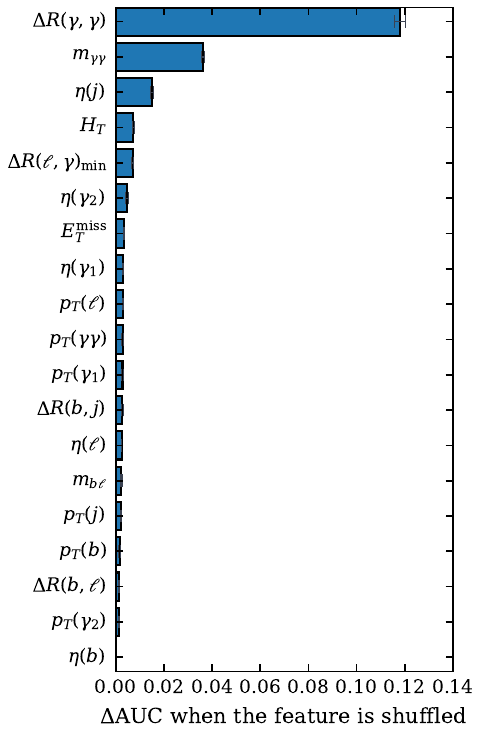}
    \caption{Drop of the test AUC when a single input variable is shuffled. The bars show the mean over ten shuffles and the error bars the standard deviation.}
    \label{fig:bdt_importance}
  \end{minipage}\hfill
  \begin{minipage}[t]{0.48\textwidth}\centering
    \includegraphics[width=\textwidth]{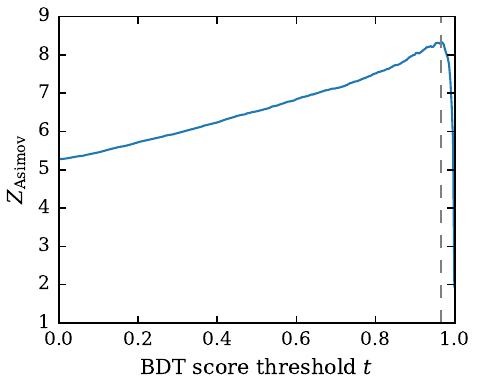}
    \caption{Asimov significance for the benchmark point $(\CGG,\Caphi)=(0,10)$ as a function of the threshold on the BDT score. The dashed line marks the maximum.}
    \label{fig:bdt_scan}
  \end{minipage}
\end{figure}

\subsection{Histogram analysis}
\label{sec:histogram}

\subsubsection{Bin-by-bin extraction of the components}
\label{sec:hist_extraction}

In the histogram method Eq.~\eqref{eq:decomp} is solved separately in every bin of a chosen variable. Let $H_{ib}=\sum_{e\in b}w_{p,e}$ be the sum of the production weights of the events of grid point $i$ that fall into bin $b$, and let $V_{ib}=\sum_{e\in b}w_{p,e}^2$ be its Monte Carlo variance. The six components in the bin are the least-squares solution
\begin{equation}
  \hat{\sigma}_{kb}=\sum_{i=1}^{15}A^{+}_{ki}\,H_{ib},\qquad
  \mathrm{Var}\,\hat{\sigma}_{kb}=\sum_{i=1}^{15}\big(A^{+}_{ki}\big)^2V_{ib},
  \label{eq:histsolve}
\end{equation}
where $A^{+}=(A^{T}A)^{-1}A^{T}$ is the pseudo-inverse of the design matrix of Section~\ref{sec:amplitudes}. The production weight $w_p$ divides out the branching ratio of the individual run, so that the rate in every bin is a quadratic form in the couplings, and at this order in $1/\fa$ the extraction is exact up to the Monte Carlo noise. The first line of Eq.~\eqref{eq:histsolve} is the same linear map that gives the classifier weights in Eq.~\eqref{eq:uweights}, applied to histograms instead of to events.

The binnings of the one-dimensional distributions are given in Table~\ref{tab:binning}. For the parameter estimation of Section~\ref{sec:results} we use two-dimensional templates in $\dR_{\gamma\gamma}$ and $\pT^{\gamma\gamma}$ with the bin edges $\dR_{\gamma\gamma}=0.4,\,0.75,\,1.0,\,1.5,\,2.2,\,3.0$ and $\pT^{\gamma\gamma}=0,\,50,\,100,\,150,\,250,\,400\GeV$, which gives $25$ bins.

\begin{table}[t]
  \centering
  \begin{tabular}{lcc}
    \toprule
    variable & range & number of bins \\
    \midrule
    $\dR_{\gamma\gamma}$ & $0.4$ to $3.0$ & $13$ \\
    $\pT^{\gamma\gamma}$ & $0$ to $400\GeV$ & $20$ \\
    $\pT(\gamma_1)$ & $20$ to $300\GeV$ & $14$ \\
    $\pT(\ell)$ & $25$ to $250\GeV$ & $15$ \\
    $\pT(b)$ & $25$ to $300\GeV$ & $11$ \\
    $\eta(j)$ & $-2.5$ to $2.5$ & $10$ \\
    $m_{b\ell}$ & $0$ to $250\GeV$ & $10$ \\
    $H_T$ & $50$ to $800\GeV$ & $15$ \\
    \bottomrule
  \end{tabular}
  \caption{Binning of the one-dimensional distributions used for the component extraction and for the closure test.}
  \label{tab:binning}
\end{table}

\subsubsection{Closure test}
\label{sec:closure}

The decomposition can be tested without any additional simulation by leaving one grid point out. For a held-out point $j$ we solve Eq.~\eqref{eq:histsolve} with the 14 other points and the corresponding $14\times6$ design matrix $A_{(-j)}$, and predict the distribution at the coupling values of the point $j$,
\begin{equation}
  H^{\rm pred}_{jb}=a_j\,A^{+}_{(-j)}\,H_{(-j)\,b},\qquad
  \mathrm{Var}\,H^{\rm pred}_{jb}=\big(a_jA^{+}_{(-j)}\big)^2V_{(-j)\,b},
\end{equation}
where $a_j=c(\theta_j)$ is the coefficient vector of Eq.~\eqref{eq:decomp} at the held-out point. The prediction is compared with the simulated distribution of the point $j$ with
\begin{equation}
  \frac{\chi^2}{\mathrm{ndf}}=\frac{1}{n_{\rm bins}}\sum_b\frac{\big(H^{\rm pred}_{jb}-H_{jb}\big)^2}{\mathrm{Var}\,H^{\rm pred}_{jb}+V_{jb}},
\end{equation}
where the sum runs over the bins of the held-out sample that are not empty and $n_{\rm bins}$ is their number. No parameter is fitted to the held-out point, so $n_{\rm bins}$ is the number of degrees of freedom. A value of $\chi^2/\mathrm{ndf}$ close to one means that the six-component model describes the held-out point within the Monte Carlo errors. A value well above one means either that the model is missing something, or that the Monte Carlo errors are underestimated. The same test is applied to the classifier method, with the held-out point removed from the training of the classifier and with the prediction errors taken from the bootstrap of Section~\ref{sec:cls_errors}. The results for both methods are given in Section~\ref{sec:closure_results}.

\subsection{Classifiers}
\label{sec:classifiers}

In the histogram method every bin is solved on its own, so each bin carries its own Monte Carlo noise and only one or two variables can be used at a time. A multi-class classifier uses all 18 kinematic variables of an event at once, and its output can be turned into a weight for each of the six components.

\subsubsection{From classifier outputs to component weights}
\label{sec:cls_weights}

Let $p_i(x)$ be the density of the kinematic variables $x$ of an event at grid point $i$, and let $n_i$ be the number of Monte Carlo events of that point. We pool all events of the 15 points, with $N=\sum_i n_i$, and train a classifier that predicts from which point an event comes. Its output $q_i(x)$ is the probability of point $i$, and for a calibrated classifier
\begin{equation}
  q_i(x)=\frac{n_i\,p_i(x)}{\sum_j n_j\,p_j(x)}=\frac{n_i\,p_i(x)}{N\,p_{\rm pool}(x)} ,
\end{equation}
so that $q_i(x)\,N/n_i$ is the density ratio $p_i(x)/p_{\rm pool}(x)$. This is the usual way in which a classifier is used to estimate a likelihood ratio~\cite{Cranmer:2015bka,Brehmer:2018kdj,Brehmer:2018eca}. Let $\bar{w}_i$ be the mean production weight of the events of point $i$, so that $\bar{w}_in_i=Y_i$ is the expected number of events of that point. The components follow from Eq.~\eqref{eq:decomp}, and for the densities they read $\sigma_k\,p_k(x)=\sum_iA^{+}_{ki}\,Y_i\,p_i(x)$ with the pseudo-inverse $A^{+}=(A^{T}A)^{-1}A^{T}$. We therefore assign to every event $e$ of the pooled sample the six weights
\begin{equation}
  u_{e,k}=\sum_{i=1}^{15}A^{+}_{ki}\,\bar{w}_i\,q_i(x_e),\qquad k=1,\dots,6 .
  \label{eq:uweights}
\end{equation}
Filling any histogram of the pooled events with the weight $u_{e,k}$ gives, up to Monte Carlo fluctuations, the component $\sigma_k$ in that histogram, because $\sum_e u_{e,k}\,\delta(x-x_e)\to\sum_iA^{+}_{ki}\bar{w}_in_ip_i(x)$. The weights have both signs, so the interference components can be negative where they should be. The same weights can be used for any variable, for the two-dimensional templates of Section~\ref{sec:results} and for the total rate, and no choice of binning enters the training.

\subsubsection{Classifier and cross-fitting}
\label{sec:cls_training}

The classifier is again a histogram-based gradient-boosted tree ensemble with 15 output classes. It uses 18 input variables, which are the 19 variables of Section~\ref{sec:selection} without $\mgg$, since the diphoton mass is fixed by $\ma$ in the signal. It has $100$ boosting iterations, a learning rate of $0.1$, at most $15$ leaves per tree, at least $40$ events per leaf and an $L_2$ regularisation of $1$, and is trained on the signal events inside the window $|\mgg-50|<3\GeV$.

If an event were classified by a model that has been trained on it, the output $q_i(x_e)$ would be biased towards the true class and the weights of Eq.~\eqref{eq:uweights} would be biased with it. Cross-fitting~\cite{Chernozhukov2018} avoids this. The events are split at random into three folds, fixed once before any resampling, and the output for an event comes from the classifier trained on the other two folds. The accuracy in the 15-class problem is $0.10$, against $1/15=0.07$ for a random guess. This is low, and neighbouring grid points have similar kinematics. The method needs only a calibrated $q_i(x)$, which the closure test of Section~\ref{sec:results} checks.

\subsubsection{Errors from a bootstrap}
\label{sec:cls_errors}

The weights $u_{e,k}$ of one event are correlated through the common classifier outputs, so the sum $\sum_eu_{e,k}^2$ is not a valid estimate of the variance of a template. We estimate the errors with a bootstrap~\cite{Efron:1979bxm}. The events of each grid point are resampled with replacement, the classifiers are trained again, and the templates are recomputed. The error of a template bin is the standard deviation over the resamples. For the six component templates we use $20$ resamples. For each prediction of a held-out point in the closure test the number of resamples is $3$, which is small, and the errors quoted for the closure test have a corresponding statistical uncertainty.
\section{Numerical results}
\label{sec:results}

All results are for $\ma=50\GeV$, an integrated luminosity of $3000\ifb$ and, unless stated otherwise, $\fa=10\TeV$. The cases $\ma=25\GeV$ and $\ma=100\GeV$ will be given in Sections~\ref{sec:ma25} and~\ref{sec:ma100}.

\subsection[Event yields and cut-based sensitivity]{Event yields and cut-based sensitivity}
\label{sec:yields}

Tables~\ref{tab:cutflow} and~\ref{tab:cutflowbg} give the expected number of events after each step of the selection for three signal points and for the backgrounds. The three points are the benchmark $(\CGG,\Caphi)=(0,10)$, the point $(1,10)$ and the point $(1,0)$. The preselection of Section~\ref{sec:selection} keeps $30.97$ of the $174.26$ signal events of the benchmark and $84.34$ of the $791.91$ background events. The window $|\mgg-50|<3\GeV$ then removes $71\%$ of the remaining background and only $2\%$ of the benchmark signal. With the tighter window $|\mgg-50|<2\GeV$ and the requirement $\dR_{\gamma\gamma}<1$ the benchmark signal is $20.72$ events on a background of $3.29$ events, which gives $\Zas=7.35$. The extra row with $\pT^{\gamma\gamma}>80\GeV$ does not change any entry, as explained in Section~\ref{sec:selection}.

\begin{table}[t]
  \centering
  \footnotesize
  \begin{tabular}{lcccc}
\toprule
selection & $(\CGG,\Caphi)=(0,10)$ & $(1,10)$ & $(1,0)$ & $\Zas$ for $(0,10)$ \\
\midrule
all generated events & 174.26 & 48.27 & 15.40 & 5.98 \\
$\geq 2\gamma$ & 61.45 & 16.69 & 4.41 & 4.30 \\
exactly 1 lepton & 38.49 & 10.29 & 2.57 & 3.60 \\
$\geq 2$ jets & 37.30 & 10.01 & 2.53 & 3.53 \\
$\geq 1$ $b$-jet & 30.97 & 8.28 & 2.20 & 3.19 \\
$|\mgg-50|<3\GeV$ & 30.31 & 8.09 & 2.14 & 5.28 \\
$|\mgg-50|<2\GeV$ & 28.39 & 7.49 & 1.98 & 5.80 \\
$\dR_{\gamma\gamma}<1$ & 20.72 & 5.52 & 1.61 & 7.35 \\
$\pT^{\gamma\gamma}>80\GeV$ & 20.72 & 5.52 & 1.61 & 7.35 \\
\bottomrule
\end{tabular}

  \caption{Expected number of signal events at $\Lint=3000\ifb$ and $\fa=10\TeV$ after each selection step, for three coupling points, and the Asimov significance of Eq.~\eqref{eq:asimov} for the first point against the total background of Table~\ref{tab:cutflowbg}. The rows are cumulative.}
  \label{tab:cutflow}
\end{table}

\begin{table}[t]
  \centering
  \footnotesize
  \begin{tabular}{lccccc}
\toprule
selection & $\ttgg$ (semilep.) & $tbj\gamma\gamma$ & $Wb\bar{b}j\gamma\gamma$ & $\ttgg$ (dilep.) & total \\
\midrule
all generated events & 407.31 & 186.97 & 110.91 & 86.71 & 791.91 \\
$\geq 2\gamma$ & 86.66 & 46.99 & 27.03 & 23.90 & 184.59 \\
exactly 1 lepton & 47.54 & 27.50 & 15.75 & 11.69 & 102.47 \\
$\geq 2$ jets & 47.44 & 26.70 & 14.75 & 11.23 & 100.13 \\
$\geq 1$ $b$-jet & 41.03 & 22.03 & 11.50 & 9.77 & 84.34 \\
$|\mgg-50|<3\GeV$ & 12.00 & 6.56 & 3.36 & 2.33 & 24.25 \\
$|\mgg-50|<2\GeV$ & 8.02 & 4.37 & 2.24 & 1.51 & 16.13 \\
$\dR_{\gamma\gamma}<1$ & 1.77 & 0.69 & 0.50 & 0.32 & 3.29 \\
$\pT^{\gamma\gamma}>80\GeV$ & 1.77 & 0.69 & 0.50 & 0.32 & 3.29 \\
\bottomrule
\end{tabular}

  \caption{Expected number of background events at $\Lint=3000\ifb$ after each selection step. The rows are cumulative.}
  \label{tab:cutflowbg}
\end{table}

The cut-based sensitivity over the whole grid is shown in Table~\ref{tab:zgrid}, for the cuts $|\mgg-50|<2\GeV$ and $\dR_{\gamma\gamma}<1$ with a total background of $B=3.29$ events ($1627$ Monte Carlo events). The significance is largest along $\CGG=0$ and grows with $|\Caphi|$. It exceeds $3$ only for $\CGG=0$ and $|\Caphi|\geq3$, and it is below $3$ for all points with $\CGG=\pm1$. The asymmetry between $\Caphi=+10$ and $\Caphi=-10$ is small, for example $7.35$ against $7.05$ at $\CGG=0$.

\begin{table}[t]
  \centering
  \begin{tabular}{rccccc}
\toprule
 & \multicolumn{5}{c}{$\Caphi$} \\
$\CGG$ & $-10$ & $-3$ & $0$ & $3$ & $10$ \\
\midrule
$-1$ & 5.06 / 2.33 & 1.66 / 0.85 & 1.34 / 0.70 & 1.80 / 0.92 & 5.33 / 2.44 \\
$0$ & 19.63 / 7.05 & 8.96 / 3.78 & 6.48 / 2.88 & 9.75 / 4.05 & 20.72 / 7.35 \\
$1$ & 5.25 / 2.41 & 1.91 / 0.97 & 1.61 / 0.83 & 2.10 / 1.06 & 5.52 / 2.51 \\
\bottomrule
\end{tabular}

  \caption{Signal events $S$ and Asimov significance $\Zas$ (entries $S$\,/\,$\Zas$) after the cut-based selection $|\mgg-50|<2\GeV$, $\dR_{\gamma\gamma}<1$, for every point of the coupling grid at $\fa=10\TeV$ and $\Lint=3000\ifb$. The background is $B=3.29$ events.}
  \label{tab:zgrid}
\end{table}

\subsection{BDT compared with the cut-based selection}
\label{sec:bdt_results}

Figure~\ref{fig:bdt_bar} and Table~\ref{tab:bdt} compare the BDT of Section~\ref{sec:ml} with the cut-based selection on the same test events. For the cut-based selection we use $|\mgg-50|<2\GeV$, $\dR_{\gamma\gamma}<1$ and $\pT^{\gamma\gamma}>100\GeV$, which keeps $3.3$ background events, and the BDT threshold of Section~\ref{sec:bdt_wp}, which keeps $2.0$. The BDT gives the higher significance at all 15 points, with gains between $14\%$ and $25\%$ and a mean gain of $19\%$. At the benchmark the significance is $8.34$ for the BDT and $7.23$ for the cuts. These numbers refer to the test half only and to $\pT^{\gamma\gamma}>100\GeV$, so the cut-based value differs slightly from $7.35$ in Table~\ref{tab:zgrid}. The signal yields of the two selections agree within about $5\%$ at every point, so the gain comes from the smaller background.

\begin{figure}[t]
  \centering
  \includegraphics[width=\textwidth]{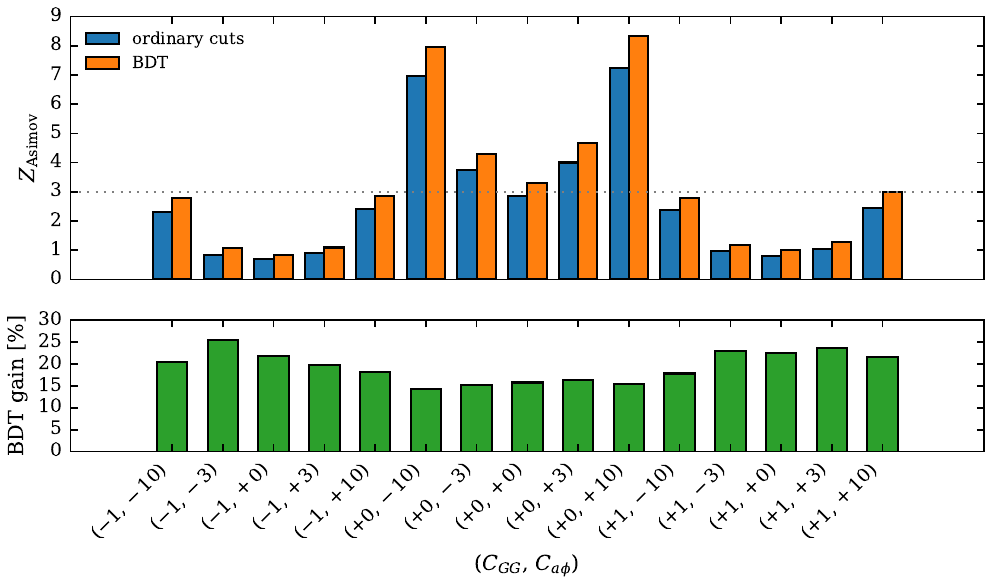}
  \caption{Top: Asimov significance of the cut-based selection and of the BDT for the 15 coupling points $(\CGG,\Caphi)$, at $\fa=10\TeV$ and $\Lint=3000\ifb$. The dotted line marks $\Zas=3$. Bottom: relative gain of the BDT.}
  \label{fig:bdt_bar}
\end{figure}

\begin{table}[t]
  \centering
  \begin{tabular}{rrcccc}
\toprule
$\CGG$ & $\Caphi$ & $S_{\rm BDT}$ & $\Zas^{\rm BDT}$ & $S_{\rm cuts}$ & $\Zas^{\rm cuts}$ \\
\midrule
$-1$ & $-10$ & 5.13 & 2.78 & 4.99 & 2.31 \\
$-1$ & $-3$ & 1.70 & 1.06 & 1.64 & 0.85 \\
$-1$ & $0$ & 1.31 & 0.84 & 1.32 & 0.69 \\
$-1$ & $3$ & 1.75 & 1.09 & 1.79 & 0.91 \\
$-1$ & $10$ & 5.27 & 2.85 & 5.24 & 2.41 \\
$0$ & $-10$ & 19.73 & 7.97 & 19.30 & 6.97 \\
$0$ & $-3$ & 8.80 & 4.31 & 8.82 & 3.74 \\
$0$ & $0$ & 6.31 & 3.30 & 6.38 & 2.85 \\
$0$ & $3$ & 9.71 & 4.66 & 9.59 & 4.00 \\
$0$ & $10$ & 21.01 & 8.34 & 20.26 & 7.23 \\
$1$ & $-10$ & 5.16 & 2.79 & 5.15 & 2.37 \\
$1$ & $-3$ & 1.91 & 1.18 & 1.89 & 0.96 \\
$1$ & $0$ & 1.58 & 0.99 & 1.57 & 0.81 \\
$1$ & $3$ & 2.11 & 1.29 & 2.06 & 1.04 \\
$1$ & $10$ & 5.60 & 2.99 & 5.37 & 2.46 \\
\bottomrule
\end{tabular}

  \caption{Signal events and Asimov significance of the BDT and of the cut-based selection at the 15 coupling points, evaluated on the test half of the sample.}
  \label{tab:bdt}
\end{table}

\subsection{Components and closure tests}
\label{sec:closure_results}

Table~\ref{tab:components} lists the total of each component after the preselection and the window $|\mgg-50|<3\GeV$, in events at $\Lint=3000\ifb$ and $\fa=10\TeV$ with the branching ratio divided out, for the binning of $\pT^{\gamma\gamma}$ of Table~\ref{tab:binning}. The two methods agree within the errors of the histogram fit for all six components. The squares $\sigma_2$ and $\sigma_3$ are the largest, and $\sigma_5$ is the only component with a negative total. The interference terms are small compared with the squares in the regime studied here. The term $\sigma_6$ from $\CWW\CGG$ is about $8$--$9\%$ of the sum of the squares $\sigma_2$ and $\sigma_3$ for the three masses (Tables~\ref{tab:components}, \ref{tab:components25} and \ref{tab:components100}). At $\Caphi=10$, for example, the linear term $\Caphi\sigma_4$ amounts to $1.8$ events, while $\Caphi^2\sigma_1$ amounts to about $64$ events.

\begin{table}[t]
  \centering
  \begin{tabular}{lcc}
\toprule
component & histogram fit & classifier \\
\midrule
$\sigma_1$ ($\Caphi^2$) & $0.645\pm0.004$ & $0.644$ \\
$\sigma_2$ ($\CWW^2$) & $8.261\pm0.204$ & $8.261$ \\
$\sigma_3$ ($\CGG^2$) & $9.261\pm0.292$ & $9.262$ \\
$\sigma_4$ ($\Caphi\CWW$) & $0.181\pm0.032$ & $0.182$ \\
$\sigma_5$ ($\Caphi\CGG$) & $-0.059\pm0.041$ & $-0.062$ \\
$\sigma_6$ ($\CWW\CGG$) & $1.564\pm0.187$ & $1.543$ \\
\bottomrule
\end{tabular}

  \caption{Total of each of the six components at $\fa=10\TeV$ and $\Lint=3000\ifb$ (production level, $\mathrm{BR}$ divided out), summed over the $\pT^{\gamma\gamma}$ bins of Table~\ref{tab:binning}. The histogram column gives the Monte Carlo error from Eq.~\eqref{eq:histsolve}.}
  \label{tab:components}
\end{table}

Figure~\ref{fig:components} shows the six components as a function of $\dR_{\gamma\gamma}$, $\pT^{\gamma\gamma}$ and $\eta(j)$, for the histogram fit and for the classifier. The two sets of points follow each other in all panels. The bootstrap errors of the classifier are smaller than the histogram errors. For the three variables of the figure the ratio of the two errors, averaged over the bins, lies between $0.37$ and $0.72$ depending on the component, and it is largest for $\sigma_1$. Averaged over the eight variables of Table~\ref{tab:binning} and the six components, the ratio is $0.48$.

\begin{figure}
  \centering
  \includegraphics[width=0.77\textwidth]{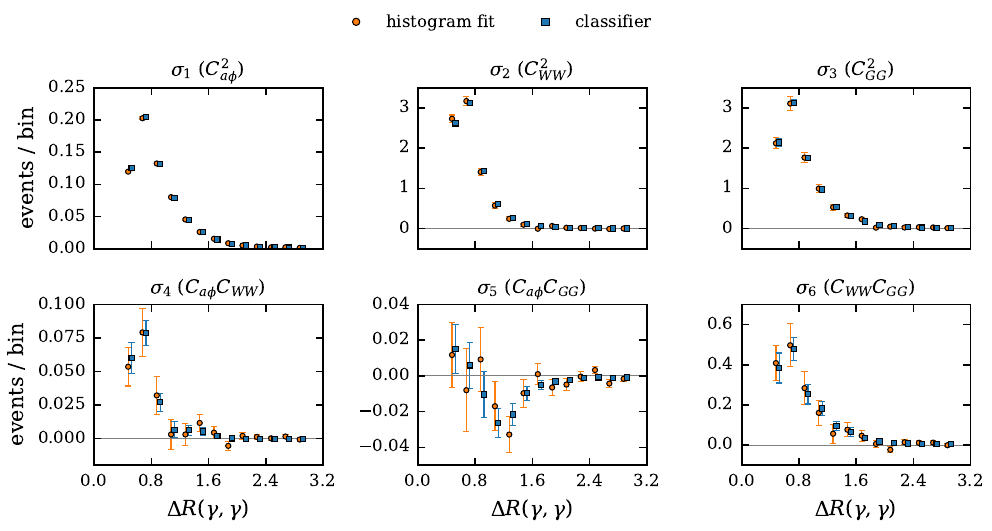}\\[4pt]
  \includegraphics[width=0.77\textwidth]{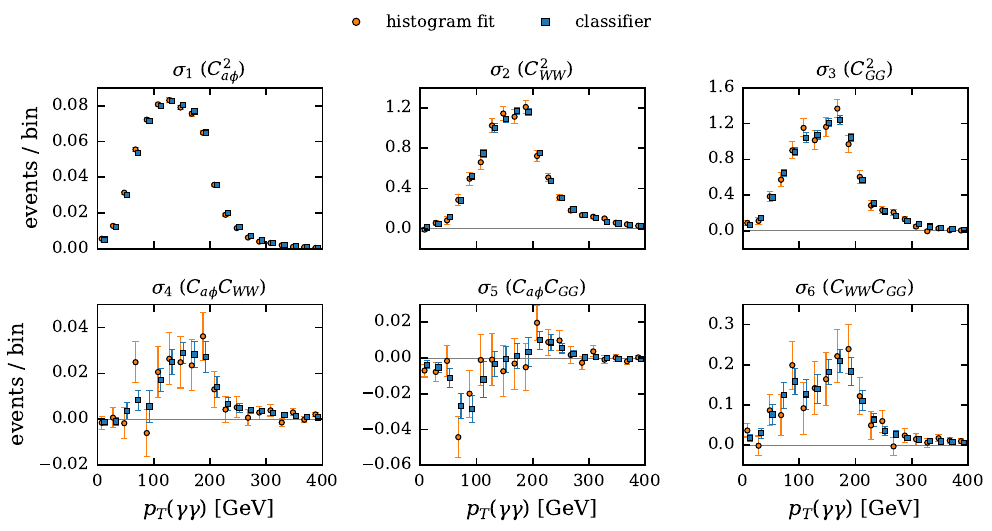}\\[4pt]
  \includegraphics[width=0.77\textwidth]{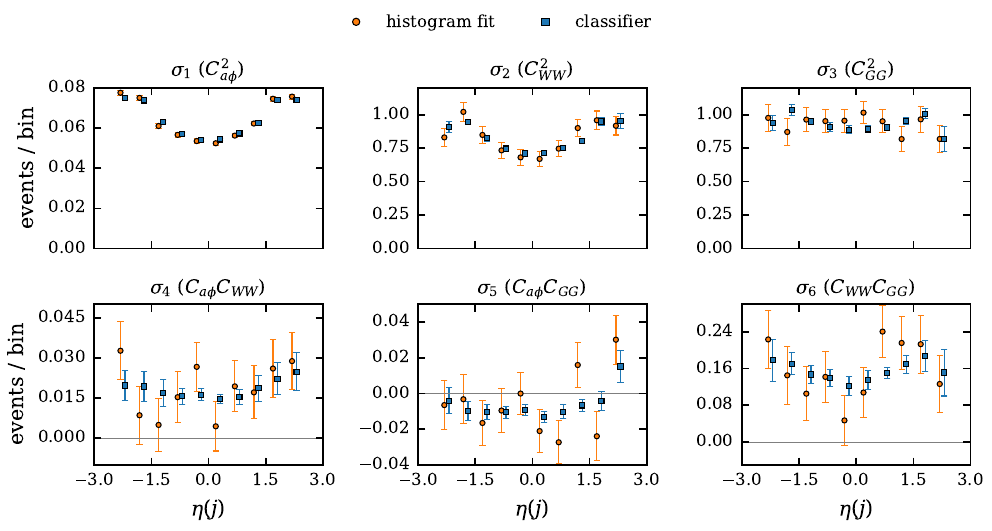}
  \caption{The six components in bins of $\dR_{\gamma\gamma}$ (top), $\pT^{\gamma\gamma}$ (middle) and $\eta(j)$ (bottom), in events per bin at $\fa=10\TeV$ and $\Lint=3000\ifb$ with the branching ratio divided out. Orange circles: histogram fit. Blue squares: classifier. Error bars: Monte Carlo error for the histogram fit and bootstrap error for the classifier.}
  \label{fig:components}
\end{figure}

The closure tests of Section~\ref{sec:closure} are summarised in Figure~\ref{fig:closure_bar}. Averaged over the 15 held-out points and the eight variables, $\chi^2/\mathrm{ndf}$ is $1.00$ for the histogram method and $1.21$ for the classifier. Individual entries range from $0.21$ to $2.41$ for the histogram method and from $0.24$ to $3.56$ for the classifier. The largest value of the classifier, $3.56$, is found for $\pT(b)$ with the held-out point $(\CGG,\Caphi)=(1,-3)$, and the largest of the histogram method, $2.41$, for $\pT(b)$ with $(0,3)$. The means per variable lie between $0.80$ and $1.26$ for the histogram method and between $1.07$ and $1.31$ for the classifier. The predicted total rate agrees with the simulated one to between $0.97$ and $1.04$ for both methods, and the largest deviation, $4\%$, is at the held-out point $(0,0)$. The classifier errors on the predictions are smaller than the histogram ones by a factor of $0.44$ on average, between $0.41$ and $0.47$ for the individual variables. The excess of the classifier $\chi^2/\mathrm{ndf}$ over one can come from a small bias of the classifier or from the small number of bootstrap resamples, and we have not separated the two. Three examples of held-out predictions are shown in Figure~\ref{fig:closure}.

\begin{figure}[t]
  \centering
  \includegraphics[width=\textwidth]{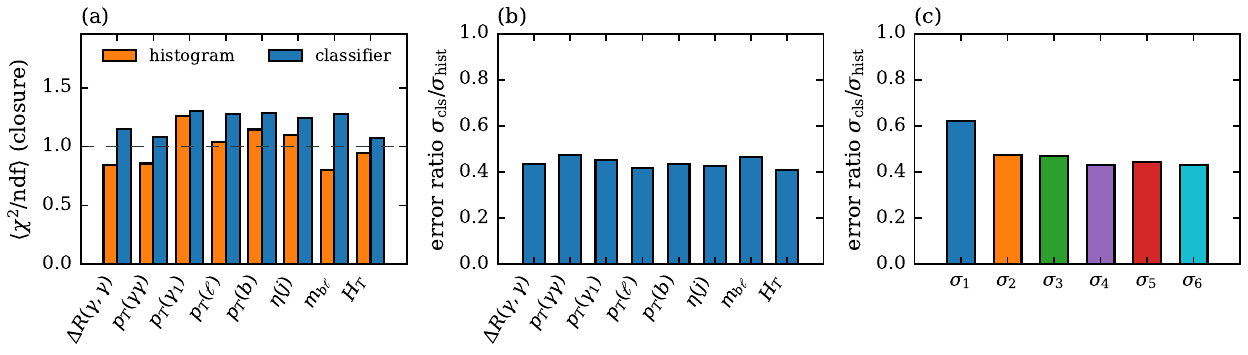}
  \caption{Histogram method compared with the classifier method in the closure test. (a) Mean $\chi^2/\mathrm{ndf}$ of the held-out predictions over the 15 coupling points, for each variable. (b) Ratio of the classifier error to the histogram error of the held-out predictions. (c) The same ratio for the error of each of the six component templates, averaged over bins and variables.}
  \label{fig:closure_bar}
\end{figure}

\begin{figure}[t]
  \centering
  \includegraphics[width=0.32\textwidth]{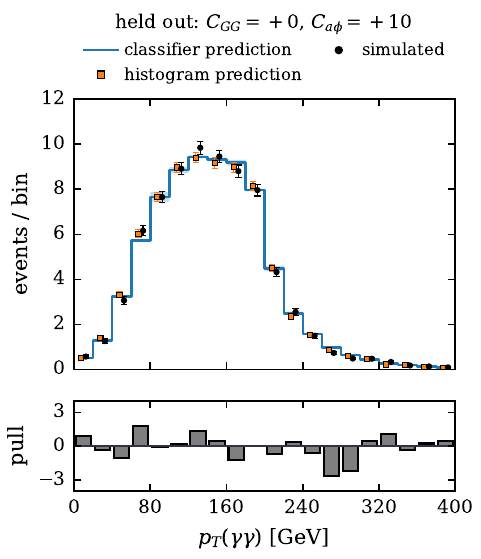}\hfill
  \includegraphics[width=0.32\textwidth]{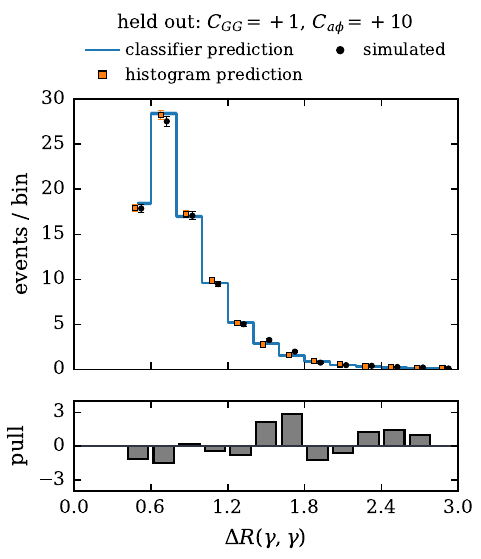}\hfill
  \includegraphics[width=0.32\textwidth]{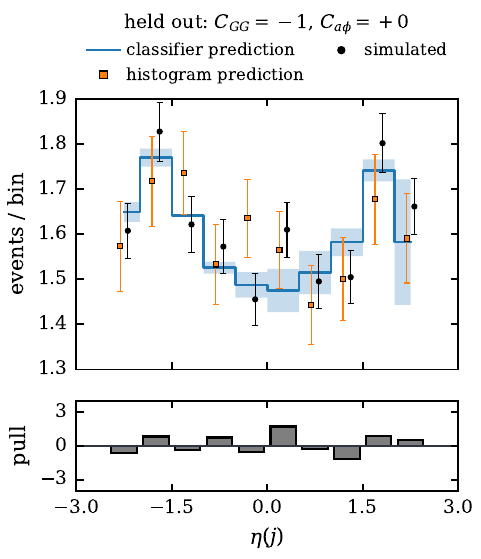}
  \caption{Held-out predictions in the closure test. Left: $\pT^{\gamma\gamma}$ with $(\CGG,\Caphi)=(0,10)$ held out. Middle: $\dR_{\gamma\gamma}$ with $(1,10)$. Right: $\eta(j)$ with $(-1,0)$. The blue line and band are the classifier prediction with its bootstrap error, the orange squares are the histogram prediction, and the black points are the simulated sample of the held-out point. The lower panels show the pull of the classifier prediction.}
  \label{fig:closure}
\end{figure}

\subsection{Estimate of the allowed parameter region}
\label{sec:fit}

\subsubsection*{Procedure}

We estimate how well $\Caphi$ and $\CGG$ can be determined by using the component templates in a fit to Asimov data~\cite{Cowan:2010js}. The expected data are the full model of Eq.~\eqref{eq:mu} at a true coupling point $\theta_0$ plus the background, with no statistical fluctuation. The data are binned in the $25$ two-dimensional bins of $\dR_{\gamma\gamma}$ and $\pT^{\gamma\gamma}$ of Section~\ref{sec:hist_extraction}. In bin $b$, the expected signal at a test point $\theta$ is $\mu_b(\theta)$ from Eq.~\eqref{eq:mu}, with the templates $T_{kb}$ of the histogram fit or of the classifier. The variance in each bin is
\begin{equation}
  V_b=\mu_b(\theta_0)+B_b+\delta\mu_b^2 ,
\end{equation}
where $B_b$ is the expected background and $\delta\mu_b^2$ is the variance of the signal templates, propagated from the Monte Carlo errors through the linear combination of the grid points that gives $\mu_b(\theta_0)$. For the classifier templates $\delta\mu_b$ is the histogram value multiplied by a factor $r$. The background normalisation is a nuisance parameter with a Gaussian constraint of $20\%$. With $D_b=\mu_b(\theta)-\mu_b(\theta_0)$ the test statistic is
\begin{equation}
  \chi^2(\theta)=\min_{x}\Big[\sum_b\frac{\big(D_b+x\,B_b\big)^2}{V_b}+\frac{x^2}{(0.20)^2}\Big],
\end{equation}
and the minimisation over $x$ is done analytically. The expected background at $\Lint=3000\ifb$ after the preselection and the window $|\mgg-50|<3\GeV$ is $24.3$ events ($12\,174$ Monte Carlo events), and the background in each bin is not allowed to fall below $0.02$ events. We scan $\Caphi\in[-12,12]$ in steps of $0.25$ and $\CGG\in[-1.6,1.6]$ in steps of $0.04$, which covers an area of $76.8$ in the $(\Caphi,\CGG)$ plane. The $95\%$ C.L. allowed region is the set of points with $\chi^2<5.99$, the quantile of a $\chi^2$ distribution for two degrees of freedom, and we quote its area. A region that fills the scan range corresponds to no constraint.

We compare five set-ups. The first two use only the rate: \emph{rate, loose} uses all events in the binned region as a single bin, and \emph{rate, tight} uses only the bins with $\dR_{\gamma\gamma}<1$ and $\pT^{\gamma\gamma}>100\GeV$. The other three use the $25$ bins: \emph{histogram} uses the templates of Section~\ref{sec:histogram}, \emph{classifier} the templates of Section~\ref{sec:classifiers}, and \emph{squares only} the classifier templates with the three interference terms set to zero in the model, while the Asimov data keep all six terms. We study the true points $(\CGG,\Caphi)=(0,10)$, $(1,10)$ and $(1,0)$ at $\fa=10,5,3,2\TeV$.

\subsubsection*{Allowed regions}

Figure~\ref{fig:regions} shows the allowed regions, and Table~\ref{tab:areas} gives their areas. For the true point $(0,10)$ the signal in the binned region is $S=30$, $121$, $336$ and $756$ events at $\fa=10$, $5$, $3$ and $2\TeV$, against a background of $24$ events. For $(1,10)$ it is $8$, $32$, $90$ and $202$ events, and for $(1,0)$ it is $2$, $8$, $24$ and $53$ events.

\begin{figure}[t]
  \centering
  \includegraphics[width=\textwidth]{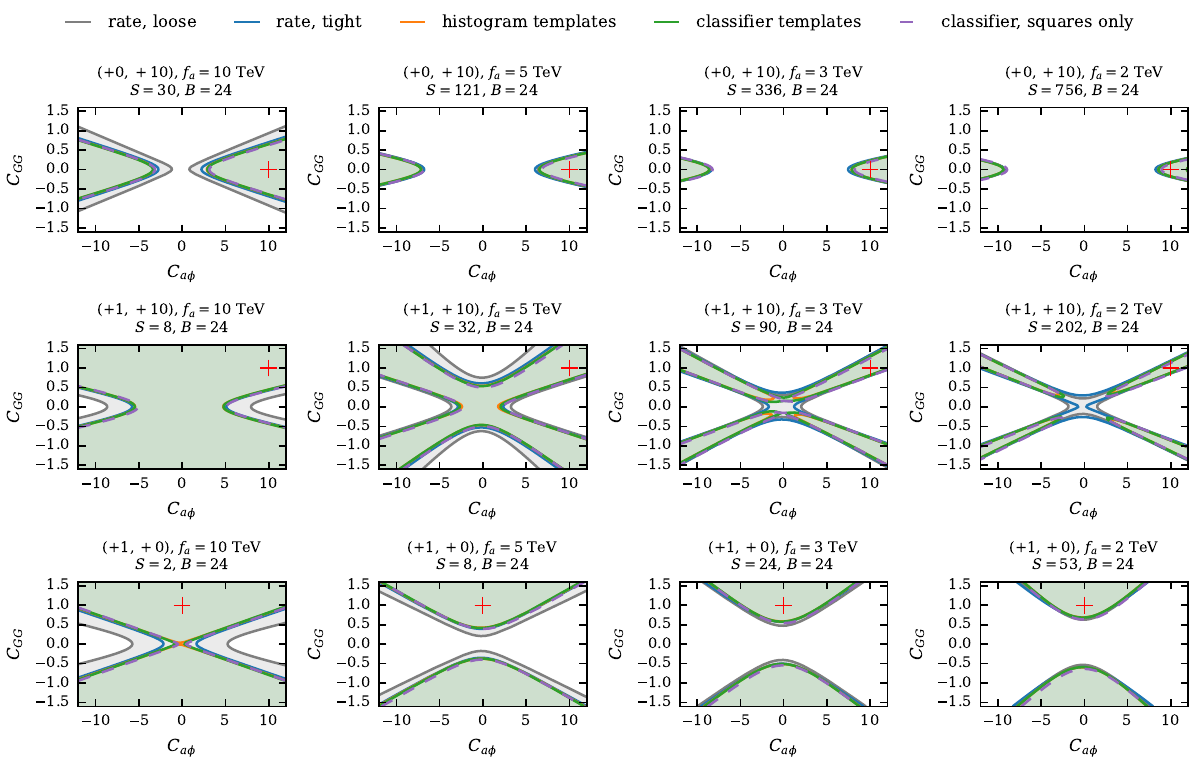}
  \caption{$95\%$ C.L. allowed regions in the $(\Caphi,\CGG)$ plane for the five set-ups. The rows are the true points $(\CGG,\Caphi)=(0,10)$, $(1,10)$ and $(1,0)$, and the columns are $\fa=10$, $5$, $3$ and $2\TeV$. The red cross marks the truth. The regions of the rate-loose and of the classifier set-up are shaded. The panel titles give the signal $S$ and the background $B$ in the binned region.}
  \label{fig:regions}
\end{figure}

\begin{table}[t]
  \centering
  \footnotesize
  \begin{tabular}{rrccccc}
\toprule
truth $(\CGG,\Caphi)$ & $\fa$ [TeV] & rate, loose & rate, tight & histogram & classifier & squares only \\
\midrule
$(0,10)$ & 2 & 2.30 & 2.50 & 2.27 & 2.27 & 2.34 \\
 & 3 & 3.33 & 3.60 & 3.25 & 3.25 & 3.20 \\
 & 5 & 6.02 & 6.26 & 5.61 & 5.59 & 5.54 \\
 & 10 & 26.37 & 18.14 & 16.36 & 16.22 & 16.20 \\
\midrule
$(1,0)$ & 2 & 19.15 & 19.08 & 17.77 & 17.79 & 17.90 \\
 & 3 & 26.52 & 23.97 & 23.06 & 22.96 & 23.18 \\
 & 5 & 43.75 & 34.98 & 34.00 & 33.78 & 33.82 \\
 & 10 & 69.72 & 58.28 & 55.81 & 55.98 & 55.55 \\
\midrule
$(1,10)$ & 2 & 11.59 & 12.34 & 8.09 & 8.38 & 8.40 \\
 & 3 & 19.71 & 19.57 & 15.02 & 15.85 & 15.92 \\
 & 5 & 47.82 & 38.72 & 35.64 & 35.59 & 35.67 \\
 & 10 & 75.42 & 70.07 & 69.40 & 69.37 & 69.41 \\
\bottomrule
\end{tabular}

  \caption{Area of the $95\%$ C.L. allowed region in the $(\Caphi,\CGG)$ plane for the five set-ups. The total scanned area is $76.8$.}
  \label{tab:areas}
\end{table}

The allowed area grows with $\fa$ for every true point and every set-up, as expected from the $1/\fa^2$ scaling of the signal. For the histogram templates the area for $(0,10)$ grows from $2.27$ at $\fa=2\TeV$ to $16.36$ at $10\TeV$, which is $21\%$ of the scanned range. For $(1,0)$ it grows from $17.77$ to $55.81$ ($73\%$), and for $(1,10)$ from $8.09$ to $69.40$ ($90\%$). At $\fa=10\TeV$ the data therefore constrain the parameters only for the true point $(0,10)$, and hardly at all for $(1,10)$. The regions are disconnected. For the true point $(0,10)$ they have one branch at positive and one at negative $\Caphi$, and for $(1,10)$ and $(1,0)$ they also extend to negative $\CGG$ and, for $(1,10)$, to negative $\Caphi$. The rate depends on the squares of the couplings to good approximation, since the interference terms are small, and the shapes of the distributions of the two signs are close to each other.

The shape information helps most at small $\fa$. Relative to the rate-only measurement with tight cuts, the histogram templates reduce the area by about $9\%$ to $10\%$ for $(0,10)$ at all four values of $\fa$ (ratios $0.91$, $0.90$, $0.90$, $0.90$), by $3\%$ to $7\%$ for $(1,0)$, and by $34\%$, $23\%$, $8\%$ and $1\%$ for $(1,10)$ at $\fa=2$, $3$, $5$ and $10\TeV$. The loose rate-only selection gives a larger area than the tight one in eight of the twelve cases. At $\fa=10\TeV$ and truth $(0,10)$ its area is $26.37$ against $18.14$ for the tight rate and $16.36$ for the histogram templates.

\subsubsection*{Histogram templates compared with classifier templates}

Figure~\ref{fig:fitbar} compares the areas obtained with the two sets of templates. The classifier templates give the same allowed area as the histogram templates to within $-0.9\%$ and $+5.5\%$, and on average $100.6\%$ of the histogram value. For ten of the twelve cases the difference is below $1\%$ in absolute value. The two exceptions are the true point $(1,10)$ at $\fa=2\TeV$ and $3\TeV$, where the classifier area is larger by $3.6\%$ and $5.5\%$. These two cases have the smallest allowed areas of the $(1,10)$ truth, $8.09$ and $15.02$. We have not investigated the origin of the difference.

\begin{figure}[t]
  \centering
  \includegraphics[width=0.9\textwidth]{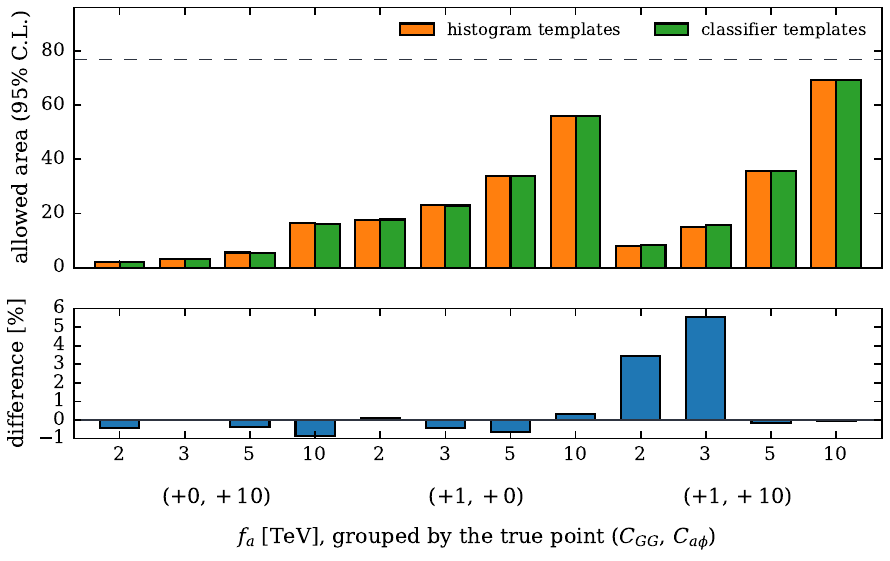}
  \caption{Area of the $95\%$ C.L. allowed region for the histogram templates and for the classifier templates, for each true point and $\fa$. The dashed line is the total scanned area. The lower panel shows the relative difference (classifier $-$ histogram)/histogram.}
  \label{fig:fitbar}
\end{figure}

\subsubsection*{Effect of the interference terms}

The last column of Table~\ref{tab:areas} shows that the squares-only model gives areas within about $3\%$ of those of the full classifier model in all twelve cases. Table~\ref{tab:squares} shows how it fits the data. The minimum of $\chi^2$ is at most $0.18$ and the $\chi^2$ at the true point is at most $0.55$, so the data generated with all six terms are described by the squares-only model at the present statistical precision. The best fit is not at the true point, however. The squares-only $\chi^2$ is symmetric under $\Caphi\to-\Caphi$ and under $\CGG\to-\CGG$, so the signs of the best-fit couplings are not determined. The signs in Table~\ref{tab:squares} follow the order of the scan, and only the magnitudes are meaningful. For the true point $(0,10)$ the best-fit $|\Caphi|$ is $10.5$ for all four values of $\fa$, which is a shift of the magnitude from $10$ to $10.5$. A model without interference terms depends on the couplings only through $\Caphi^2$ and $\CGG^2$, and the shift in magnitude absorbs the part of the rate that comes from the interference. The full model is not symmetric, since the interference terms change sign, but they are small. The sign information is carried only by these terms, and at the present precision they are too small to remove the mirror solutions. The same statement is valid for all the other true points and for all the other ALP masses considered in this paper. With the statistics of this study, the interference terms therefore change where the best fit lies, but they do not change the size of the allowed region.

\begin{table}[t]
  \centering
  \footnotesize
  \begin{tabular}{rrrcccc}
\toprule
truth $(\CGG,\Caphi)$ & $\fa$ [TeV] & $S$ & best-fit $\CGG$ & best-fit $\Caphi$ & $\chi^2_{\min}$ & $\chi^2$ at truth \\
\midrule
$(0,10)$ & 10 & 30.2 & $0.00$ & $-10.50$ & 0.00 & 0.02 \\
$(0,10)$ & 5 & 120.9 & $0.00$ & $-10.50$ & 0.02 & 0.08 \\
$(0,10)$ & 3 & 335.9 & $0.00$ & $-10.50$ & 0.07 & 0.24 \\
$(0,10)$ & 2 & 755.7 & $-0.04$ & $-10.50$ & 0.18 & 0.55 \\
$(1,10)$ & 10 & 8.1 & $0.80$ & $-8.25$ & 0.00 & 0.01 \\
$(1,10)$ & 5 & 32.3 & $-0.76$ & $-7.75$ & 0.00 & 0.05 \\
$(1,10)$ & 3 & 89.9 & $-0.76$ & $-7.75$ & 0.01 & 0.15 \\
$(1,10)$ & 2 & 202.2 & $-0.76$ & $-7.75$ & 0.02 & 0.35 \\
$(1,0)$ & 10 & 2.1 & $0.92$ & $-0.50$ & 0.00 & 0.00 \\
$(1,0)$ & 5 & 8.5 & $0.92$ & $-0.50$ & 0.00 & 0.02 \\
$(1,0)$ & 3 & 23.5 & $0.96$ & $-1.25$ & 0.00 & 0.09 \\
$(1,0)$ & 2 & 52.9 & $0.96$ & $-1.25$ & 0.01 & 0.24 \\
\bottomrule
\end{tabular}

  \caption{Fit of the squares-only model to Asimov data that contain all six terms. $S$ is the expected signal in the binned region. The last two columns give the minimum of $\chi^2$ and its value at the true point. The squares-only model is symmetric under $\Caphi\to-\Caphi$ and $\CGG\to-\CGG$, so the signs of its best-fit values are arbitrary. The full model is not symmetric, since the interference terms change sign, but they are small.}
  \label{tab:squares}
\end{table}
\subsection{Results for \texorpdfstring{$\ma=25\GeV$}{ma = 25 GeV}}
\label{sec:ma25}

\begin{figure}[t]
  \centering
  \includegraphics[width=\textwidth]{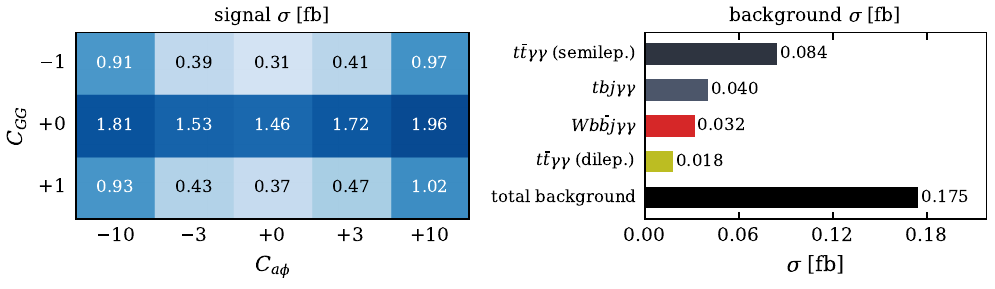}
  \caption{Total cross sections at $\fa=1\TeV$ and $\ma=25\GeV$. Left: signal for the 15 coupling points, in fb, as given by \texttt{MadGraph}. The cross sections include the branching ratio $a\to\gamma\gamma$. Right: the four background processes and their sum. No fiducial cuts are applied.}
  \label{fig:xsec25}
\end{figure}

The analysis chain of the $\ma=50\GeV$ case is repeated for $\ma=25\GeV$ with a new signal grid and new background samples. The signal grid has the same 15 coupling points, with $2.5\times10^{4}$ events per point. The backgrounds are the same four processes, generated with the window $15<\mgg<35\GeV$ and $5\times10^{4}$ events each. The generator and detector settings are those of Section~\ref{sec:setup}.
The cross sections reported by \texttt{MadGraph} for these runs are shown in Figure~\ref{fig:xsec25}. 
The selection of Section~\ref{sec:selection} is unchanged, except that the window of the cut-based reference is $|\mgg-25|<1\GeV$. The signal cross sections at $\fa=1\TeV$, including the branching ratio, lie between $0.31$ and $1.96$~fb, and the four backgrounds add up to $0.175$~fb ($0.084$, $0.040$, $0.032$ and $0.018$~fb for $t\bar t\gamma\gamma$ semileptonic, $tbj\gamma\gamma$, $Wb\bar bj\gamma\gamma$ and $t\bar t\gamma\gamma$ dileptonic). The signal is smaller than at $50\GeV$ for two reasons. The branching ratio into photons is lower when $\Caphi\neq0$, because the fermion widths scale as $\ma$ while the diphoton width scales as $\ma^3$. The generator cuts on the photons also remove a larger part of the phase space for a lighter ALP.

\paragraph{Acceptance.}
The detector simulation reduces the acceptance strongly. Only $13.7\%$ of the signal events at $(\CGG,\Caphi)=(0,10)$ and $16.5\%$ of the background events contain two photons (Table~\ref{tab:cutflow25}). The $\dR_{\gamma\gamma}$ distribution of both signal and background starts at $0.5$ and has no entries below. We attribute this to the photon isolation of the detector card, which uses a cone of $0.5$ and a maximal transverse-momentum ratio of $0.12$ and counts the second photon of a collimated pair as activity in the cone. For two collinear photons $\dR_{\gamma\gamma}\simeq2\ma/\pT^{\gamma\gamma}$, so the requirement $\dR_{\gamma\gamma}>0.5$ removes ALPs with $\pT^{\gamma\gamma}\gtrsim100\GeV$ at $\ma=25\GeV$, against about $200\GeV$ at $\ma=50\GeV$. A dedicated reconstruction of merged photons would recover part of this acceptance and is not attempted here.

\begin{table}[t]
  \centering
  \begin{tabular}{lrrrr}
\toprule
 & $(0,10)$ & $(1,10)$ & $(1,0)$ & background \\
\midrule
Generated events & 58.73 & 30.53 & 11.10 & 523.53 \\
$\geq 2\gamma$ & 8.04 & 4.01 & 1.02 & 86.26 \\
1 lepton & 4.93 & 2.50 & 0.59 & 47.42 \\
$\geq 2$ jets & 4.78 & 2.42 & 0.57 & 46.31 \\
$\geq 1$ $b$-jet & 4.01 & 1.98 & 0.49 & 38.94 \\
$|\mgg-25|<3\GeV$ & 3.93 & 1.95 & 0.47 & 11.48 \\
$|\mgg-25|<1\GeV$ & 3.35 & 1.72 & 0.41 & 3.76 \\
$\dR_{\gamma\gamma}<1$ & 3.24 & 1.65 & 0.40 & 3.24 \\
$\pT^{\gamma\gamma}>40\GeV$ & 3.24 & 1.65 & 0.40 & 3.24 \\
\bottomrule
\end{tabular}

  \caption{Expected number of events after each selection step for $\ma=25\GeV$, $\fa=10\TeV$ and $3000\ifb$. The three signal points are given by $(\CGG,\Caphi)$ and the last column is the sum of the four backgrounds. The first five rows are the preselection.}
  \label{tab:cutflow25}
\end{table}

\paragraph{Cut-based sensitivity.}
Inside $|\mgg-25|<3\GeV$ the background is $11.5$ events, and the tighter window $|\mgg-25|<1\GeV$ keeps $3.76$ of them and $85\%$ of the signal at $(0,10)$. After $\dR_{\gamma\gamma}<1$ the signal is $3.24$ and the background $3.24$ events, which gives $Z=1.58$ at $(0,10)$ for $\fa=10\TeV$. A further requirement $\pT^{\gamma\gamma}>40\GeV$ removes no events, in line with $\dR_{\gamma\gamma}\gtrsim0.5$. In the scan of the window, $\dR_{\gamma\gamma}$ and $\pT^{\gamma\gamma}$ the maximum is at $|\mgg-25|<1\GeV$ and $\pT^{\gamma\gamma}>60\GeV$, with $Z=1.66$, and the $\dR_{\gamma\gamma}$ requirement is then redundant. This is $5\%$ above the selection used here, which is within the fluctuation expected from scanning many combinations, and we keep $\dR_{\gamma\gamma}<1$ and $\pT^{\gamma\gamma}>40\GeV$. The significance over the grid is in Table~\ref{tab:zgrid25}. It ranges from $0.18$ at $(-1,0)$ to $1.58$ at $(0,10)$, so no point reaches $2\sigma$ at $\fa=10\TeV$, and the rest of the study uses smaller values of $\fa$.

\begin{table}[t]
  \centering
  \begin{tabular}{rccccc}
\toprule
$\CGG\backslash\Caphi$ & $-10$ & $-3$ & $0$ & $3$ & $10$ \\
\midrule
$-1$ & 0.76 & 0.26 & 0.18 & 0.28 & 0.86 \\
$+0$ & 1.56 & 0.99 & 0.57 & 1.03 & 1.58 \\
$+1$ & 0.80 & 0.29 & 0.22 & 0.31 & 0.85 \\
\bottomrule
\end{tabular}

  \caption{Asimov significance of the cut-based selection for $\ma=25\GeV$, $\fa=10\TeV$ and $3000\ifb$, with $|\mgg-25|<1\GeV$, $\dR_{\gamma\gamma}<1$ and $\pT^{\gamma\gamma}>40\GeV$ ($B=3.24$ events).}
  \label{tab:zgrid25}
\end{table}

\paragraph{BDT.}
The BDT of Section~\ref{sec:ml} is trained on $12\,228$ events and tested on $12\,228$ events, with $239$ trees and an AUC of $0.966$ on the training half and $0.903$ on the test half. The threshold $0.939$, chosen for $(0,10)$, keeps $2.5$ signal events and $1.1$ background events, which correspond to $209$ background Monte Carlo events, and gives $Z=1.89$ against $1.55$ for the cuts, whose background on the same events is $3.2$. The BDT is better at all 15 points (Table~\ref{tab:bdt25}), with gains between $14\%$ and $34\%$ and a mean of $27\%$.

\begin{table}[t]
  \centering
  \begin{tabular}{rrrrr}
\toprule
$(\CGG,\Caphi)$ & $S_{\rm BDT}$ & $Z_{\rm BDT}$ & $S_{\rm cuts}$ & $Z_{\rm cuts}$ \\
\midrule
$(-1,-10)$ & 1.18 & 0.98 & 1.47 & 0.77 \\
$(-1,-3)$ & 0.40 & 0.36 & 0.50 & 0.27 \\
$(-1,0)$ & 0.26 & 0.24 & 0.33 & 0.18 \\
$(-1,3)$ & 0.39 & 0.35 & 0.52 & 0.28 \\
$(-1,10)$ & 1.34 & 1.09 & 1.70 & 0.88 \\
$(0,-10)$ & 2.34 & 1.77 & 3.18 & 1.56 \\
$(0,-3)$ & 1.51 & 1.22 & 1.94 & 0.99 \\
$(0,0)$ & 0.88 & 0.75 & 1.07 & 0.57 \\
$(0,3)$ & 1.67 & 1.33 & 2.03 & 1.03 \\
$(0,10)$ & 2.53 & 1.89 & 3.16 & 1.55 \\
$(1,-10)$ & 1.11 & 0.93 & 1.52 & 0.79 \\
$(1,-3)$ & 0.41 & 0.37 & 0.52 & 0.28 \\
$(1,0)$ & 0.32 & 0.29 & 0.41 & 0.22 \\
$(1,3)$ & 0.48 & 0.43 & 0.59 & 0.32 \\
$(1,10)$ & 1.37 & 1.11 & 1.64 & 0.85 \\
\bottomrule
\end{tabular}

  \caption{Signal yield and Asimov significance of the BDT and of the cut-based selection on the test events, for $\ma=25\GeV$, $\fa=10\TeV$ and $3000\ifb$.}
  \label{tab:bdt25}
\end{table}

\paragraph{Components and closure.}
The totals of the six components at $\fa=10\TeV$ are given in Table~\ref{tab:components25}. The two methods agree within $1\%$ for $\sigma_1$, $\sigma_2$, $\sigma_3$ and $\sigma_6$ and within $6\%$ for $\sigma_4$ and $\sigma_5$. The terms with the top operator are small. The interference term $\sigma_4$ is $0.095$ events against $\sigma_1=0.235$ for the square, and $\sigma_5$ is $-0.036$, while the $\CWW\CGG$ interference $\sigma_6$ is $0.31$. At $\Caphi=10$ the linear term $\Caphi\sigma_4$ amounts to about $1$ event, against $24$ events for $\Caphi^2\sigma_1$. The classifier has an accuracy of $0.09$ in the 15-class problem. In the leave-one-out closure tests the mean $\chi^2/\mathrm{ndf}$ is $1.02$ for the histograms and $1.32$ for the classifier, to be compared with $1.00$ and $1.21$ at $\ma=50\GeV$. The largest classifier values occur for the held-out point $(0,0)$, with $4.8$, $5.8$ and $2.8$ for $\dR_{\gamma\gamma}$, $\pT^{\gamma_1}$ and $\pT^{\gamma\gamma}$, which is the point with the fewest events after the window ($739$). The mean ratio of the classifier and histogram errors is $0.51$ for the closure predictions and $0.56$ for the templates. Because the classifier closure is above one, we multiply the closure ratio by $\sqrt{1.32}$, which gives $0.59$, and use $r=0.60$ as the factor of the fit.

\begin{table}[t]
  \centering
  \begin{tabular}{lrr}
\toprule
component & histogram & classifier \\
\midrule
$\sigma_1\ (\Caphi^2)$ & $0.235$ & $0.236$ \\
$\sigma_2\ (\CWW^2)$ & $1.546$ & $1.530$ \\
$\sigma_3\ (\CGG^2)$ & $2.294$ & $2.304$ \\
$\sigma_4\ (\Caphi\CWW)$ & $0.095$ & $0.097$ \\
$\sigma_5\ (\Caphi\CGG)$ & $-0.036$ & $-0.034$ \\
$\sigma_6\ (\CWW\CGG)$ & $0.307$ & $0.312$ \\
\bottomrule
\end{tabular}

  \caption{Totals of the six components for $\ma=25\GeV$, in events at $\fa=10\TeV$ and $3000\ifb$, from the histogram and the classifier methods.}
  \label{tab:components25}
\end{table}

\paragraph{Allowed regions.}
The allowed regions at $95\%$ C.L. in the $(\Caphi,\CGG)$ plane are shown in Figure~\ref{fig:regions25} and the areas in Table~\ref{tab:areas25}. The procedure is that of Section~\ref{sec:fit}, with the true points $(0,10)$, $(1,10)$ and $(1,0)$ and $\fa$ between $1$ and $5\TeV$. The signal yield at $\fa=10\TeV$ is too small for a useful region. The background in the binned region is $12$ events. For $(0,10)$ the signal is $16$, $44$, $99$ and $398$ events at $\fa=5$, $3$, $2$ and $1\TeV$, and the allowed area of the classifier templates falls from $62$ to $5.6$ (the area of the whole scanned region is $76.8$). For $(1,10)$ the signal is $8$ events at $5\TeV$ and the whole scanned region is allowed. For $(1,0)$ the signal is $2$ events at $5\TeV$ and $46$ events at $1\TeV$. Every region is symmetric under $\Caphi\to-\Caphi$, so the sign of $\Caphi$ is not determined. This follows from the small size of $\sigma_4$ and $\sigma_5$ noted above, and it differs from the case $\ma=50\GeV$.

\begin{figure}[t]
  \centering
  \includegraphics[width=\textwidth]{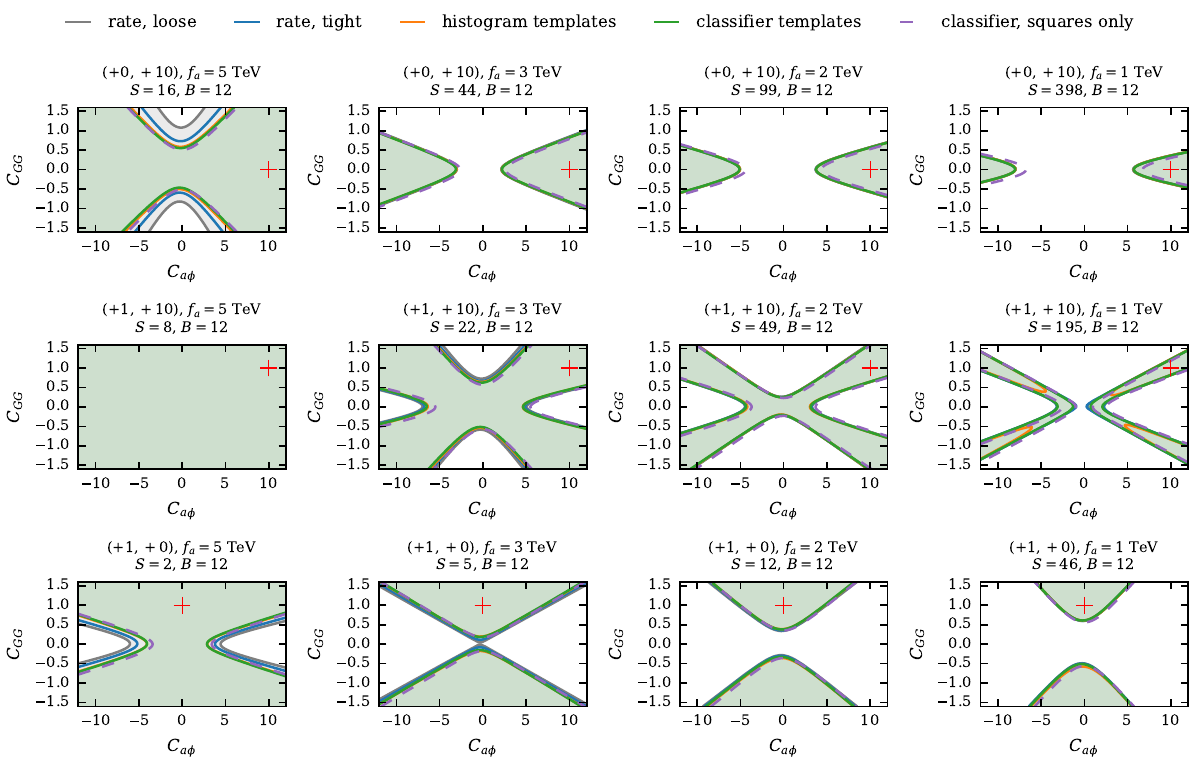}
  \caption{Allowed regions at $95\%$ C.L. for $\ma=25\GeV$ and $3000\ifb$. Rows are the true points $(\CGG,\Caphi)=(0,10)$, $(1,10)$ and $(1,0)$ (cross), columns are $\fa=5$, $3$, $2$ and $1\TeV$. The lines are the five set-ups of Section~\ref{sec:fit}. The top of each panel gives the signal and background yields.}
  \label{fig:regions25}
\end{figure}

The classifier templates give areas that agree with the histogram templates to between $-2.6\%$ and $+2.8\%$ at all points but one, with a mean of $103.3\%$ of the histogram value over all points. The exception is $(1,10)$ at $\fa=1\TeV$, where the histogram area ($9.27$) is $31\%$ smaller than all other estimates at this point (Figure~\ref{fig:fitbar25}), so that the classifier is $45\%$ larger. We take this as a fluctuation of the histogram templates, which have larger errors than the classifier templates. Relative to the rate-only measurement with tight cuts, the classifier templates reduce the area by at most $8\%$ (at $(0,10)$ and $\fa=5\TeV$) and the histogram templates by at most $6\%$ apart from the same outlier ($34\%$). The shape information therefore gives only a small gain at $\ma=25\GeV$. The rate-only measurement with loose cuts is not better than that with tight cuts.

\begin{table}[t]
  \centering
  \resizebox{\textwidth}{!}{%
\begin{tabular}{rrccccc}
\toprule
truth $(\CGG,\Caphi)$ & $\fa$ [TeV] & rate, loose & rate, tight & histogram & classifier & squares only \\
\midrule
$(0,10)$ & 1 & 5.63 & 5.70 & 5.72 & 5.57 & 5.52 \\
 & 2 & 12.45 & 12.48 & 12.45 & 12.32 & 12.38 \\
 & 3 & 21.71 & 21.42 & 21.20 & 20.99 & 21.00 \\
 & 5 & 73.11 & 67.14 & 62.84 & 61.72 & 61.73 \\
\midrule
$(1,0)$ & 1 & 15.11 & 15.01 & 14.38 & 14.78 & 14.70 \\
 & 2 & 26.16 & 25.55 & 24.46 & 24.63 & 24.68 \\
 & 3 & 41.80 & 39.89 & 37.39 & 37.41 & 37.32 \\
 & 5 & 69.00 & 66.48 & 62.90 & 62.58 & 62.51 \\
\midrule
$(1,10)$ & 1 & 13.80 & 13.98 & 9.27 & 13.41 & 13.38 \\
 & 2 & 32.91 & 32.48 & 32.04 & 31.95 & 31.91 \\
 & 3 & 59.69 & 57.67 & 56.17 & 55.61 & 55.63 \\
 & 5 & 78.57 & 78.57 & 78.57 & 78.57 & 78.57 \\
\bottomrule
\end{tabular}}

  \caption{Allowed area at $95\%$ C.L. for $\ma=25\GeV$ in the units of the $(\Caphi,\CGG)$ plane. The area of the whole scanned region is $76.8$ on the grid used.}
  \label{tab:areas25}
\end{table}

\begin{figure}[t]
  \centering
  \includegraphics[width=0.9\textwidth]{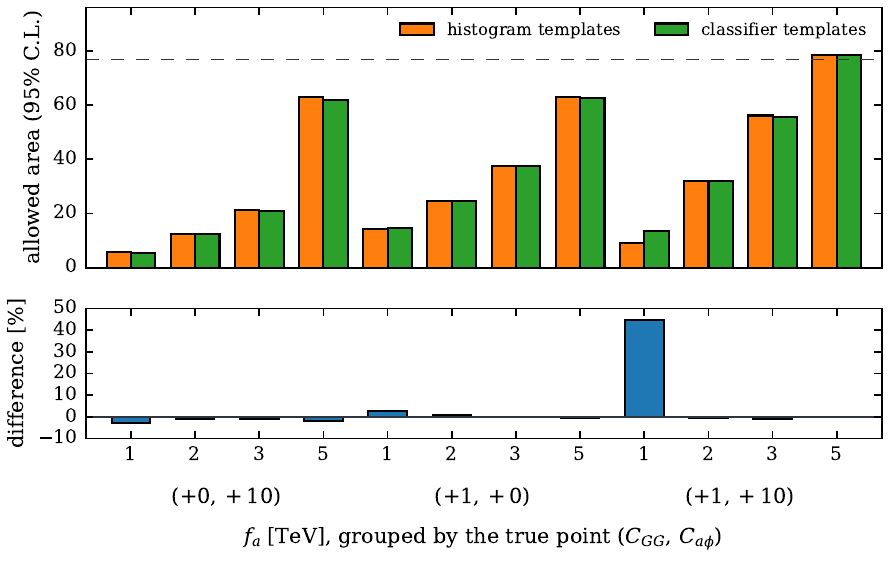}
  \caption{Allowed area for the histogram and the classifier templates for $\ma=25\GeV$ (top), and the difference of the classifier relative to the histogram (bottom), grouped by the true point. The dashed line is the area of the scanned region.}
  \label{fig:fitbar25}
\end{figure}

\paragraph{Model without interference.}
The areas of the classifier model with squares only agree with those of the full model to within $1\%$ at all points. The best-fit points of the squares-only model are displaced from the truth (Table~\ref{tab:squares25}). For $(0,10)$ the best fit is at $\Caphi=-12$, the edge of the grid, with $\CGG=0$, so the $\chi^2$ valley is flat along $\pm\Caphi$. For $(1,10)$ it is at $|\Caphi|=10.8$ to $12$ and $|\CGG|=1.0$ to $1.2$. For $(1,0)$ it is at $|\CGG|$ between $0.88$ and $0.96$, with the sign of $\CGG$ not fixed. The $\chi^2$ at the true point is at most $0.53$ in all twelve cases, so the model without interference is not excluded. The interference terms are small at $\ma=25\GeV$, and neither model can measure the sign of $\Caphi$.

\begin{table}[t]
  \centering
  \begin{tabular}{rrrrr}
\toprule
truth $(\CGG,\Caphi)$ & $\fa$ [TeV] & $S$ & best-fit $\CGG$ & best-fit $\Caphi$ \\
\midrule
$(0,10)$ & 1 & 397.8 & $0.00$ & $-12.00$ \\
 & 2 & 99.4 & $0.00$ & $-12.00$ \\
 & 3 & 44.2 & $0.00$ & $-12.00$ \\
 & 5 & 15.9 & $0.00$ & $-12.00$ \\
\midrule
$(1,10)$ & 1 & 194.7 & $1.16$ & $-12.00$ \\
 & 2 & 48.7 & $1.16$ & $-12.00$ \\
 & 3 & 21.6 & $-1.04$ & $-10.75$ \\
 & 5 & 7.8 & $-1.04$ & $-10.75$ \\
\midrule
$(1,0)$ & 1 & 46.1 & $0.96$ & $-1.00$ \\
 & 2 & 11.5 & $-0.92$ & $-0.50$ \\
 & 3 & 5.1 & $-0.92$ & $-0.50$ \\
 & 5 & 1.8 & $0.88$ & $0.00$ \\
\bottomrule
\end{tabular}

  \caption{Best-fit point of the classifier model with squares only, for $\ma=25\GeV$ and the three true points. The squares-only model is symmetric under $\Caphi\to-\Caphi$ and $\CGG\to-\CGG$, so the signs of its best-fit values are arbitrary. The full model is not symmetric, since the interference terms change sign, but they are small.}
  \label{tab:squares25}
\end{table}

\subsection{Results for \texorpdfstring{$\ma=100\GeV$}{ma = 100 GeV}}
\label{sec:ma100}

\begin{figure}[t]
  \centering
  \includegraphics[width=\textwidth]{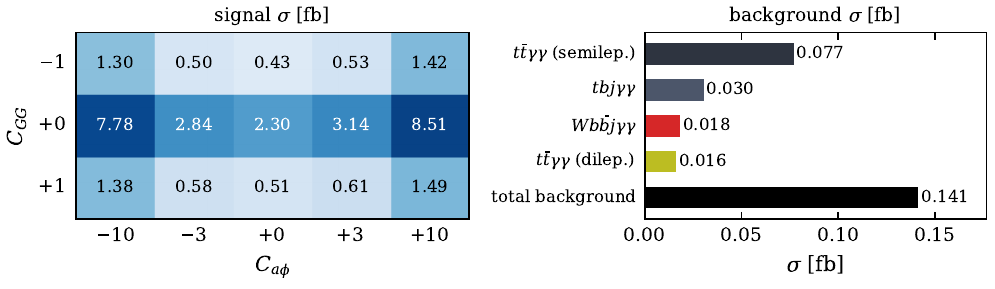}
  \caption{Total cross sections at $\fa=1\TeV$ and $\ma=100\GeV$. Left: signal for the 15 coupling points, in fb, as given by \texttt{MadGraph}. The cross sections include the branching ratio $a\to\gamma\gamma$. Right: the four background processes and their sum. No fiducial cuts are applied.}
  \label{fig:xsec100}
\end{figure}

The analysis is repeated for $\ma=100\GeV$ with the same 15 coupling points, $2.5\times10^{4}$ signal events per point and $5\times10^{4}$ events for each of the four backgrounds, generated with the window $90<\mgg<110\GeV$. The cross sections reported by \texttt{MadGraph} for these runs are shown in Figure~\ref{fig:xsec100}. The generator and detector settings are those of Section~\ref{sec:setup}, and the window of the cut-based reference is centred on $\ma=100\GeV$. For $\CWW=\CBB=1$ the $Z\gamma$ width vanishes, and the $ZZ$ and $W^+W^-$ channels are closed at $\ma=100\GeV$, so the total width of Eq.~\eqref{eq:width} is the sum of the $\gamma\gamma$, $gg$ and fermion widths. The signal cross sections at $\fa=1\TeV$, including the branching ratio, lie between $0.43$ and $8.5$~fb, and the four backgrounds add up to $0.14$~fb ($0.077$, $0.030$, $0.018$ and $0.016$~fb for $t\bar t\gamma\gamma$ semileptonic, $tbj\gamma\gamma$, $Wb\bar bj\gamma\gamma$ and $t\bar t\gamma\gamma$ dileptonic). The cross section is smallest at $\CGG=\pm1$, where the gluon width reduces $\mathrm{BR}(a\to\gamma\gamma)$ to about $11\%$.

\paragraph{Acceptance.}
Photon isolation is considerably less restrictive than in the \(m_a=25\) GeV case. Using the approximation \(\Delta R_{\gamma\gamma}\simeq 2m_a/p_T^{\gamma\gamma}\), the isolation requirement \(\Delta R_{\gamma\gamma}>0.5\) primarily removes ALPs with \(p_T^{\gamma\gamma}\gtrsim400\) GeV for \(m_a=100\) GeV. Approximately \(52\text{--}54\%\) of the signal events and \(37\%\) of the background events contain at least two photons (Table~\ref{tab:cutflow100}). The \(100\pm3\) GeV diphoton mass window retains approximately \(21\text{--}24\%\) of the generated signal events, compared with only \(5\%\) of the generated background events.

\begin{table}[t]
  \centering
  \begin{tabular}{lrrrr}
\toprule
 & $(0,10)$ & $(1,10)$ & $(1,0)$ & background \\
\midrule
Generated events & 255.30 & 44.57 & 15.29 & 424.08 \\
$\geq 2\gamma$ & 138.25 & 23.93 & 7.89 & 156.06 \\
1 lepton & 84.27 & 14.56 & 4.64 & 88.99 \\
$\geq 2$ jets & 82.09 & 14.22 & 4.59 & 87.28 \\
$\geq 1$ $b$-jet & 68.88 & 12.05 & 3.95 & 74.25 \\
$|\mgg-100|<3\GeV$ & 60.56 & 9.78 & 3.17 & 21.50 \\
$|\mgg-100|<2\GeV$ & 49.24 & 7.69 & 2.46 & 14.47 \\
$\dR_{\gamma\gamma}<1.25$ & 27.59 & 4.56 & 1.72 & 1.42 \\
$\pT^{\gamma\gamma}>150\GeV$ & 27.32 & 4.52 & 1.71 & 1.38 \\
\bottomrule
\end{tabular}

  \caption{Expected number of events after each selection step for $\ma=100\GeV$, $\fa=10\TeV$ and $3000\ifb$. The three signal points are given by $(\CGG,\Caphi)$ and the last column is the sum of the four backgrounds. The first five rows are the preselection.}
  \label{tab:cutflow100}
\end{table}

\paragraph{Cut-based sensitivity.}
After the preselection the background is $74$ events, of which $21.5$ remain in $|\mgg-100|<3\GeV$. The cuts $\dR_{\gamma\gamma}<1.25$ and $\pT^{\gamma\gamma}>150\GeV$ reduce the background to $1.4$ events and keep $27.3$ of the $68.9$ signal events at $(0,10)$, which gives $Z=10.9$. In the scan of the window, $\dR_{\gamma\gamma}$ and $\pT^{\gamma\gamma}$ the highest significance, $Z=12.0$ at $(0,10)$, is for $|\mgg-100|<3\GeV$, $\dR_{\gamma\gamma}<1.5$ and $\pT^{\gamma\gamma}>40\GeV$ ($S=42.1$, $B=3.9$ events, $1732$ background Monte Carlo events), and the $\pT^{\gamma\gamma}$ requirement has no effect on the result. We use this selection for the significances of the grid (Table~\ref{tab:zgrid100}), and call it the cut-based selection in the following. The significance exceeds $5\sigma$ for $\CGG=0$ and $\Caphi\neq0$, and for $\CGG=\pm1$ it is between $0.96$ and $2.9$, because $\mathrm{BR}(a\to\gamma\gamma)$ is small there. The difference between $10.9$ and $12.0$ is the price of the tighter requirement $\dR_{\gamma\gamma}<1.25$ and $\pT^{\gamma\gamma}>150\GeV$ which is kept in the comparison with the BDT below.

\begin{table}[t]
  \centering
  \begin{tabular}{rccccc}
\toprule
$\CGG\backslash\Caphi$ & $-10$ & $-3$ & $0$ & $3$ & $10$ \\
\midrule
$-1$ & 2.56 & 1.14 & 0.96 & 1.14 & 2.75 \\
$+0$ & 11.59 & 5.60 & 4.69 & 5.91 & 11.98 \\
$+1$ & 2.64 & 1.24 & 1.19 & 1.37 & 2.91 \\
\bottomrule
\end{tabular}

  \caption{Asimov significance of the cut-based selection for $\ma=100\GeV$, $\fa=10\TeV$ and $3000\ifb$, with $|\mgg-100|<3\GeV$, $\dR_{\gamma\gamma}<1.5$ and $\pT^{\gamma\gamma}>40\GeV$ ($B=3.9$ events).}
  \label{tab:zgrid100}
\end{table}

\paragraph{BDT.}
The BDT of Section~\ref{sec:ml} is trained on $45\,918$ events and tested on $45\,918$ events, with $239$ trees and an AUC of $0.942$ on the training half and $0.897$ on the test half. The threshold $0.929$, chosen for $(0,10)$, keeps $43.2$ signal events and $2.6$ background events, which correspond to $602$ background Monte Carlo events, and gives $Z=13.3$. The tight cuts above give $Z=10.9$ on the same events with a background of $1.4$ events. The BDT is better at all 15 points (Table~\ref{tab:bdt100}), with gains between $10\%$ and $24\%$ and a mean of $17\%$. Relative to the selection with $\dR_{\gamma\gamma}<1.5$ and $\pT^{\gamma\gamma}>40\GeV$ ($Z=12.0$) the gain at $(0,10)$ is $11\%$.

\begin{table}[t]
  \centering
  \begin{tabular}{rrrrr}
\toprule
$(\CGG,\Caphi)$ & $S_{\rm BDT}$ & $Z_{\rm BDT}$ & $S_{\rm cuts}$ & $Z_{\rm cuts}$ \\
\midrule
$(-1,-10)$ & 6.12 & 2.99 & 3.87 & 2.49 \\
$(-1,-3)$ & 2.46 & 1.35 & 1.66 & 1.21 \\
$(-1,0)$ & 2.01 & 1.13 & 1.35 & 1.00 \\
$(-1,3)$ & 2.39 & 1.32 & 1.60 & 1.16 \\
$(-1,10)$ & 6.49 & 3.14 & 4.04 & 2.58 \\
$(0,-10)$ & 40.69 & 12.76 & 25.37 & 10.33 \\
$(0,-3)$ & 15.41 & 6.25 & 10.73 & 5.54 \\
$(0,0)$ & 11.99 & 5.15 & 8.62 & 4.69 \\
$(0,3)$ & 16.58 & 6.61 & 11.13 & 5.70 \\
$(0,10)$ & 43.16 & 13.30 & 27.35 & 10.89 \\
$(1,-10)$ & 6.22 & 3.03 & 3.92 & 2.51 \\
$(1,-3)$ & 2.61 & 1.43 & 1.71 & 1.24 \\
$(1,0)$ & 2.52 & 1.38 & 1.70 & 1.23 \\
$(1,3)$ & 3.01 & 1.62 & 1.99 & 1.42 \\
$(1,10)$ & 7.07 & 3.37 & 4.41 & 2.77 \\
\bottomrule
\end{tabular}

  \caption{Signal yield and Asimov significance of the BDT and of the tight cut-based selection ($|\mgg-100|<2\GeV$, $\dR_{\gamma\gamma}<1.25$, $\pT^{\gamma\gamma}>150\GeV$) on the test events, for $\ma=100\GeV$, $\fa=10\TeV$ and $3000\ifb$.}
  \label{tab:bdt100}
\end{table}

\paragraph{Components and closure.}
The totals of the six components at $\fa=10\TeV$ are given in Table~\ref{tab:components100}. The two methods agree within $1\%$ for $\sigma_1$, $\sigma_2$, $\sigma_3$ and $\sigma_6$, and within $6\%$ for $\sigma_4$ (the values of $\sigma_5$ differ by $0.008$ events, which is below its error of about $0.05$). The top-quark terms are small. The interference term $\sigma_4$ is $0.25$ events against $\sigma_1=0.59$ for the square, and $\sigma_5$ is compatible with zero. At $\Caphi=10$ the linear term $\Caphi\sigma_4$ amounts to $2.5$ events, against $59$ events for $\Caphi^2\sigma_1$, and the $\CWW\CGG$ term $\sigma_6=2.1$ is the largest interference. The classifier has an accuracy of $0.09$ in the 15-class problem. In the leave-one-out closure tests the mean $\chi^2/\mathrm{ndf}$ is $1.58$ for the histograms and $2.49$ for the classifier, to be compared with $1.00$ and $1.21$ at $\ma=50\GeV$. The largest classifier values are for the held-out point $(0,0)$, which is the only point where $\CWW$ alone contributes, with $11.5$ for $\dR_{\gamma\gamma}$, $8.8$ for $\pT^{\gamma\gamma}$ and $8.5$ for $\pT^{\gamma_1}$. Excluding this point the values lie mostly between $0.4$ and $4$. The classifier templates are therefore only approximate at $100\GeV$. The mean ratio of the classifier and histogram errors is $0.41$ for the closure predictions and $0.47$ for the templates. We multiply the template ratio by $\sqrt{2.49}$, which gives $0.74$, and use $r=0.75$ as the factor of the fit. This is a conservative choice, as in the other two cases.

\begin{table}[t]
  \centering
  \begin{tabular}{lrr}
\toprule
component & histogram & classifier \\
\midrule
$\sigma_1\ (\Caphi^2)$ & $0.593$ & $0.592$ \\
$\sigma_2\ (\CWW^2)$ & $14.641$ & $14.656$ \\
$\sigma_3\ (\CGG^2)$ & $7.696$ & $7.699$ \\
$\sigma_4\ (\Caphi\CWW)$ & $0.256$ & $0.243$ \\
$\sigma_5\ (\Caphi\CGG)$ & $-0.045$ & $-0.053$ \\
$\sigma_6\ (\CWW\CGG)$ & $2.104$ & $2.123$ \\
\bottomrule
\end{tabular}

  \caption{Totals of the six components for $\ma=100\GeV$, in events at $\fa=10\TeV$ and $3000\ifb$, from the histogram and the classifier methods.}
  \label{tab:components100}
\end{table}

\paragraph{Allowed regions.}
The allowed regions at $95\%$ C.L. are shown in Figure~\ref{fig:regions100} and the areas in Table~\ref{tab:areas100}, for the true points $(0,10)$, $(1,10)$ and $(1,0)$ and for $\fa$ between $2$ and $10\TeV$. The background in the binned region is $19$ events and the area of the whole scanned region is $76.8$. The signal is large for $\CGG=0$: $56$, $223$, $619$ and $1392$ events at $\fa=10$, $5$, $3$ and $2\TeV$, and the allowed area of the classifier templates falls from $5.9$ to $0.89$. For $(1,10)$ the signal is $9$ events at $10\TeV$ and $228$ events at $2\TeV$, and for $(1,0)$ it is $3$ and $68$ events. Relative to the rate-only measurement with tight cuts the classifier templates reduce the area by $3\%$ to $55\%$, and by $2\%$ to $29\%$ relative to the rate-only measurement with loose cuts. Unlike at $25\GeV$ the shape information therefore matters. The gain is largest for $(1,10)$ at $\fa=2\TeV$ ($55\%$ relative to tight cuts), and it is only $5\%$ and $3\%$ for $(1,0)$ and $(1,10)$ at $\fa=10\TeV$, where the signal is only a few events.

\begin{figure}[t]
  \centering
  \includegraphics[width=\textwidth]{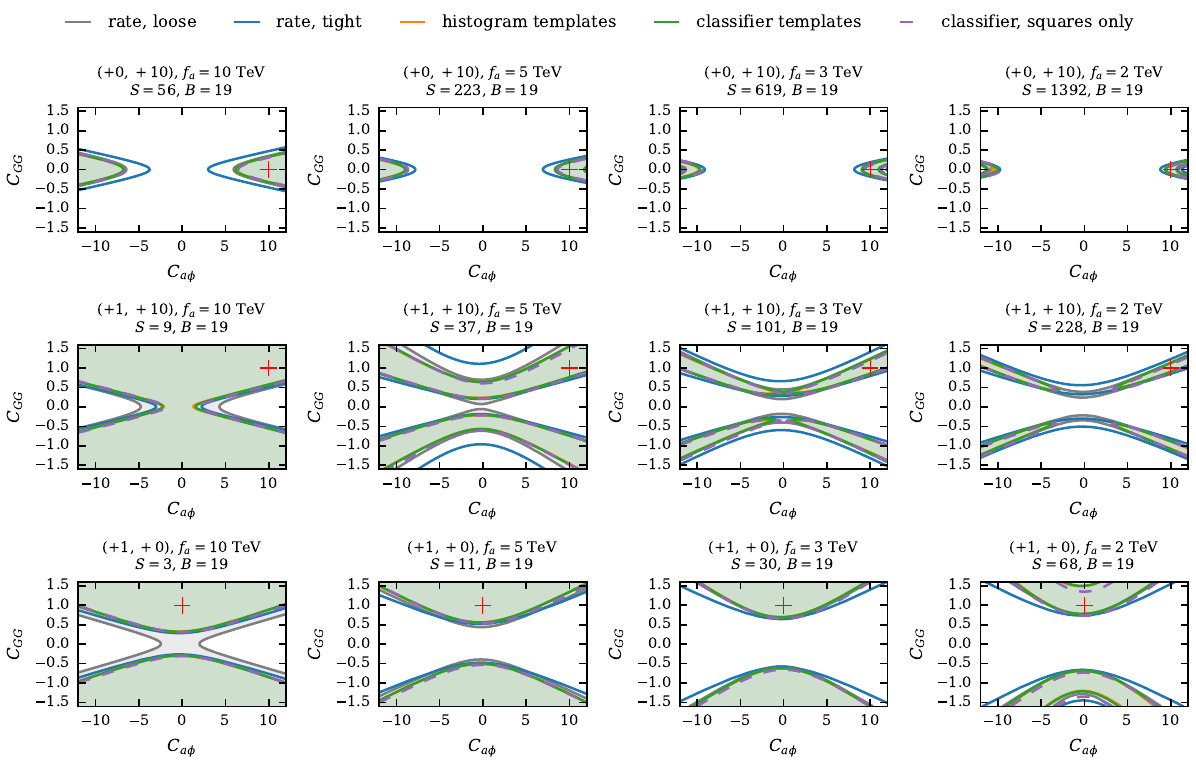}
  \caption{Allowed regions at $95\%$ C.L. for $\ma=100\GeV$ and $3000\ifb$. Rows are the true points $(\CGG,\Caphi)=(0,10)$, $(1,10)$ and $(1,0)$ (cross) and columns are the values of $\fa$. The lines are the five set-ups of Section~\ref{sec:fit}.}
  \label{fig:regions100}
\end{figure}

The classifier templates give areas that agree with the histogram templates to between $-0.3\%$ and $+6.6\%$ at all points but one, with a mean of $105.6\%$ of the histogram value over all points. The exception is $(0,10)$ at $\fa=2\TeV$, where the allowed region is small ($0.63$ for the histograms, $0.89$ for the classifier, Figure~\ref{fig:fitbar100}) and the difference of $41\%$ corresponds to few points of the scan grid. The histogram templates have larger errors, and we do not consider this difference to be significant.

\begin{table}[t]
  \centering
  \resizebox{\textwidth}{!}{%
\begin{tabular}{rrccccc}
\toprule
truth $(\CGG,\Caphi)$ & $\fa$ [TeV] & rate, loose & rate, tight & histogram & classifier & squares only \\
\midrule
$(0,10)$ & 2 & 1.05 & 1.63 & 0.63 & 0.89 & 1.06 \\
 & 3 & 1.56 & 2.43 & 1.43 & 1.51 & 1.52 \\
 & 5 & 2.62 & 4.00 & 2.53 & 2.58 & 2.64 \\
 & 10 & 6.59 & 11.35 & 5.92 & 5.92 & 5.98 \\
\midrule
$(1,0)$ & 2 & 18.55 & 25.22 & 16.13 & 16.64 & 16.74 \\
 & 3 & 25.59 & 31.01 & 24.06 & 24.22 & 24.24 \\
 & 5 & 38.68 & 39.05 & 33.93 & 33.84 & 33.82 \\
 & 10 & 61.61 & 52.86 & 50.09 & 50.00 & 50.10 \\
\midrule
$(1,10)$ & 2 & 8.83 & 13.90 & 5.86 & 6.24 & 6.44 \\
 & 3 & 14.71 & 22.55 & 11.31 & 12.06 & 11.88 \\
 & 5 & 34.45 & 46.47 & 27.67 & 28.00 & 28.04 \\
 & 10 & 68.11 & 65.67 & 63.47 & 63.52 & 63.51 \\
\bottomrule
\end{tabular}}

  \caption{Allowed area at $95\%$ C.L. for $\ma=100\GeV$ in the units of the $(\Caphi,\CGG)$ plane. The area of the whole scanned region is $76.8$ on the grid used.}
  \label{tab:areas100}
\end{table}

\begin{figure}[t]
  \centering
  \includegraphics[width=0.9\textwidth]{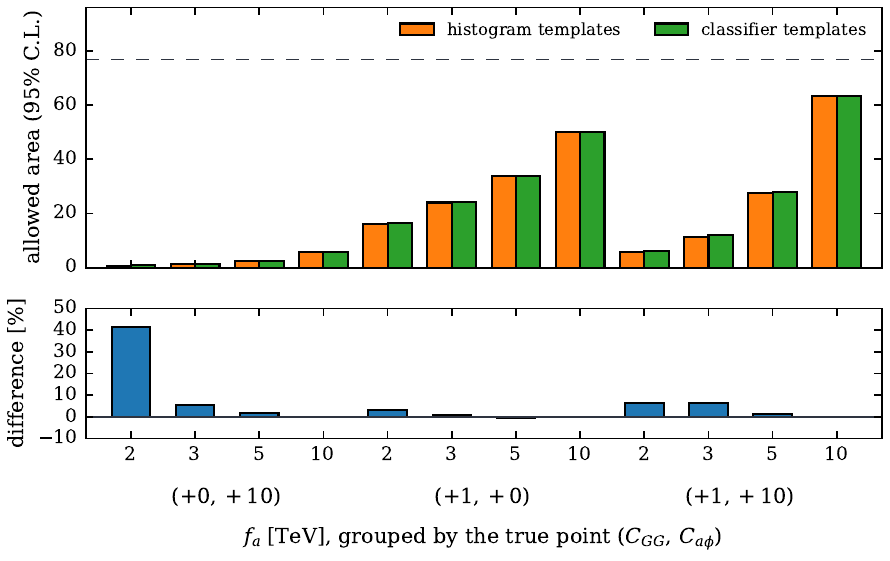}
  \caption{Allowed area for the histogram and the classifier templates for $\ma=100\GeV$ (top), and the difference of the classifier relative to the histogram (bottom), grouped by the true point. The dashed line is the area of the scanned region.}
  \label{fig:fitbar100}
\end{figure}

\paragraph{Model without interference.}
The areas of the classifier model with squares only agree with those of the full model to within about $3\%$, except for $(0,10)$ at $\fa=2\TeV$, where the full model is $19\%$ smaller ($0.89$ against $1.06$). The best-fit points of the squares-only model are displaced from the truth (Table~\ref{tab:squares100}). For $(0,10)$ the best fit is at $\Caphi=-10.25$ with $\CGG=0$, which is the mirror image of the truth, since the sign is not fixed (Table~\ref{tab:squares100}). For $(1,10)$ it is at $\Caphi\simeq-8.5$ and $\CGG\simeq-0.8$, and for $(1,0)$ at $\Caphi=-1.25$ and $\CGG=-0.96$. The $\chi^2$ at the true point is at most $1.5$ in all twelve cases, so the model without interference is not excluded. In all cases the sign of $\Caphi$ cannot be determined, because $\sigma_4$ and $\sigma_5$ are small.

\begin{table}[t]
  \centering
  \begin{tabular}{rrrrr}
\toprule
truth $(\CGG,\Caphi)$ & $\fa$ [TeV] & $S$ & best-fit $\CGG$ & best-fit $\Caphi$ \\
\midrule
$(0,10)$ & 10 & 55.7 & $0.00$ & $-10.25$ \\
 & 5 & 222.7 & $0.00$ & $-10.25$ \\
 & 3 & 618.7 & $0.00$ & $-10.25$ \\
 & 2 & 1392.0 & $0.00$ & $-10.25$ \\
\midrule
$(1,10)$ & 10 & 9.1 & $-0.84$ & $-8.50$ \\
 & 5 & 36.5 & $-0.84$ & $-8.50$ \\
 & 3 & 101.5 & $-0.84$ & $-8.50$ \\
 & 2 & 228.3 & $-0.80$ & $-8.00$ \\
\midrule
$(1,0)$ & 10 & 2.7 & $-0.96$ & $-1.25$ \\
 & 5 & 10.9 & $-0.96$ & $-1.25$ \\
 & 3 & 30.2 & $-0.96$ & $-1.25$ \\
 & 2 & 68.0 & $-0.96$ & $-1.25$ \\
\bottomrule
\end{tabular}

  \caption{Best-fit point of the classifier model with squares only, for $\ma=100\GeV$ and the three true points. The squares-only model is symmetric under $\Caphi\to-\Caphi$ and $\CGG\to-\CGG$, so the signs of its best-fit values are arbitrary. The full model is not symmetric, since the interference terms change sign, but they are small.}
  \label{tab:squares100}
\end{table}
\subsection{Comparison with existing limits}
\label{sec:limits}

In the previous subsections, we have used $f_a = 10$ TeV as a reference value to demonstrate the method. In this subsection, we compare the benchmark points with the existing limits on the photon, gluon and top couplings of the ALP, and we rescale the benchmarks that are excluded. We show the limits in terms of $g_{a\gamma\gamma} = 4/f_a$, which is the relation for $C_{WW}=C_{BB}=1$ ($1/\Lambda = g_{a\gamma\gamma}$ in the convention of Ref.~\cite{Knapen:2016moh}).

The photon limit is taken from the ATLAS measurement of light-by-light scattering and the search for ALPs in ultraperipheral Pb+Pb collisions~\cite{ATLAS:2020hii}, which gives the strongest limit on $1/\Lambda$ for $6 < m_a < 100$ GeV, assuming $\mathrm{BR}(a\to\gamma\gamma)=1$. We read the limit at $m_a = 25, 50$ and $100$ GeV, which is $0.073$, $0.110$ and $0.254$ TeV$^{-1}$, respectively, and apply it to $g_{a\gamma\gamma}\sqrt{\mathrm{BR}(a\to\gamma\gamma)}$. This gives the lower bound $f_a \geq 4\sqrt{\mathrm{BR}}/g_{\rm lim}$. The top limit is obtained in Ref.~\cite{Esser:2023fdo} from the ATLAS $t\bar t$ transverse momentum distribution, for the coupling $-i\,c_t\,m_t a/f_a\,\bar t\gamma_5 t$, as $|f_a/c_t| > 169.5$ GeV at 95\% C.L.~[Eq.~(4.6) of Ref.~\cite{Esser:2023fdo}], where $\mathcal{L}=c_t\,(\partial_\mu a/2f_a)\,\bar t\gamma^\mu\gamma_5 t$ is the same normalisation as in our Eq.~(\ref{eq:alp_top_pseudoscalar}).
Integrating by parts and using $\partial_\mu(\bar t\gamma^\mu\gamma_5 t)=2i\,m_t\,\bar t\gamma_5 t$, the operator $\mathcal{L}_f$ in Eq.~(\ref{eq:alp_top_pseudoscalar}) has exactly this form, with $c_t = C_{a\phi}$, since the factor $1/2$ in $\mathcal{L}_f$ cancels the factor $2$ from the equation of motion. Therefore, the limit becomes $f_a > 0.1695\,|C_{a\phi}|$ TeV. For the gluon coupling, we compute $\sigma(gg\to a)\times \mathrm{BR}(a\to\gamma\gamma)$ with a $K$-factor of 2 and multiply it by the acceptance of the diphoton selection, and then compare it with the observed limit on a diphoton resonance at the same mass. The limits are about $5$, $6$ and $30$ fb at $m_a = 25$, $50$ and $100$ GeV, respectively, which we read from the ATLAS~\cite{ATLAS:2022abz} and CMS~\cite{CMS:2024yhz} searches. We note that the acceptance is evaluated with our \texttt{Pythia8} setup, and it is therefore only a proxy for the fiducial region used in the experimental analyses.

In Fig.~\ref{fig:bounds_ma}, we show the three limits as a function of $m_a$ for $(C_{GG}, C_{a\phi}) = (0,10)$, $(0,3)$ and $(1,10)$. The region below all the curves is allowed. The gluon limit is absent in the first two panels since there is no gluon-fusion production for $C_{GG}=0$. The open squares denote the reference benchmarks with $f_a = 10$ TeV, and the filled dots denote the rescaled benchmarks, i.e. $f_a$ is increased up to the smallest value allowed by all the limits. For $C_{GG}=0$, the photon limit is the strongest one, and the benchmarks with $f_a = 10$ TeV are excluded at all three masses, because the minimal $f_a$ is larger than 10 TeV. The smallest allowed values are $f_a \simeq 21.5$, $23.1$ and $13.5$ TeV for $C_{a\phi}=10$, and $44.9$, $34.1$ and $15.5$ TeV for $C_{a\phi}=3$, at $m_a=25$, $50$ and $100$ GeV, respectively. The rescaled benchmarks use these values rounded up to the next $0.1$ TeV. The top limit is the weakest one in all the panels, since it requires only $f_a > 1.7$ TeV for $C_{a\phi}=10$. For $C_{GG}=1$, the gluon-fusion diphoton limit is stronger than the photon limit by more than one order of magnitude, and the allowed region is pushed to $f_a \simeq 720$, $830$ and $970$ TeV at $m_a=25$, $50$ and $100$ GeV, respectively, for $C_{a\phi}=10$.

We also show in Fig.~\ref{fig:bounds_ma} the 95\% C.L. reach of our fit (purple lines) for the classifier (solid) and for the loose rate-only analysis (dashed). We define it as the largest $f_a$ for which the fit, with the Asimov data generated at the benchmark point with the signal scaled as $1/f_a^2$ at $\mathcal{L}=3000$ fb$^{-1}$, excludes at least one point of the $(C_{a\phi},C_{GG})$ scan plane at 95\% C.L., i.e. $\chi^2 > 5.99$ for two parameters. For larger $f_a$ the signal is too small, and the fit excludes no point of the plane. Thus, the reach measures the sensitivity of the fit to the signal, and it should not be confused with the size of the allowed region, which can still be large at the reach. At $m_a = 25$ and $50$ GeV, the fit reach lies above the photon limit, e.g. the classifier reaches $f_a \simeq 5.4$ and $14.8$ TeV for $(C_{GG}, C_{a\phi})=(0,10)$, whereas the photon limit requires $f_a > 21.5$ and $23.1$ TeV. Thus, the fit does not probe any region that is not already excluded. On the other hand, at $m_a = 100$ GeV the photon limit is the weakest, and the fit reach lies below it by a factor of about 1.5 in $g_{a\gamma\gamma}$ ($f_a \simeq 20.7$ TeV for the classifier and $16.9$ TeV for the rate, compared with $13.5$ TeV from the photon limit for $C_{a\phi}=10$). Therefore, the fit still excludes part of the $(C_{GG}, C_{a\phi})$ plane at the rescaled benchmarks with $C_{GG}=0$ at this mass (circled dots). For $C_{GG}=1$, the rescaled benchmarks are well below the fit reach at all the masses. The classifier improves over the rate-only analysis by $7$--$24\%$ in $g_{a\gamma\gamma}$ for $C_{GG}=0$.

\begin{figure}[t]
\centering
\includegraphics[width=\textwidth]{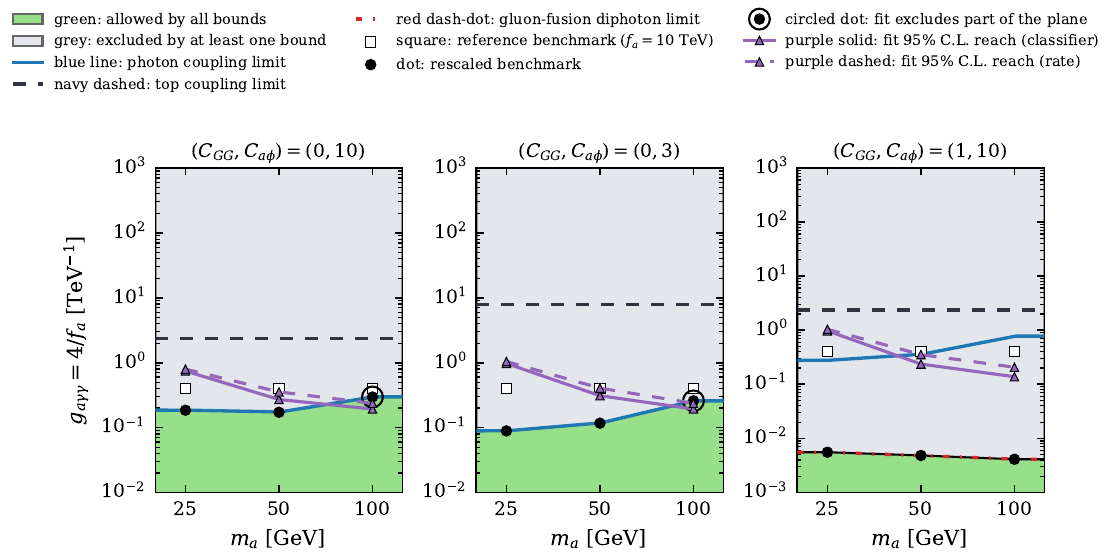}
\caption{Existing limits on $g_{a\gamma\gamma}=4/f_a$ as a function of $m_a$ for $(C_{GG},C_{a\phi}) = (0,10)$, $(0,3)$ and $(1,10)$ (left to right), with $C_{WW}=C_{BB}=1$. The green region is allowed by all the limits and the grey region is excluded by at least one of them: the photon coupling (blue line)~\cite{ATLAS:2020hii}, the top coupling (navy dashed)~\cite{Esser:2023fdo} and the gluon-fusion diphoton search (red dash-dot)~\cite{ATLAS:2022abz,CMS:2024yhz}. The squares are the benchmarks with $f_a=10$ TeV, the dots are the rescaled benchmarks, and the circled dots mark the points where the fit still excludes part of the plane. The purple lines are the 95\% C.L. reach of the fit with the classifier (solid) and with the rate (dashed). The gluon limit is absent in the first two panels since $C_{GG}=0$.}
\label{fig:bounds_ma}
\end{figure}

\section{Conclusion}
\label{sec:conclusion}

We have studied the process $pp\to t\bar{b}ja$ with $a\to\gamma\gamma$ as a probe of three ALP couplings, $\Caphi$, $\CWW$ and $\CGG$, for ALP masses of $25$, $50$ and $100\GeV$. The squared amplitude splits the rate and every distribution into three squares and three interference terms. We extracted the six components from a grid of 15 simulated coupling points with two methods. The first solves the linear problem bin by bin in histograms. The second is a multi-class gradient-boosted classifier that uses 18 variables together and returns an event weight for each component. In leave-one-out closure tests at $50\GeV$ the mean $\chi^2/\mathrm{ndf}$ is $1.00$ for the histograms and $1.21$ for the classifier, and the bootstrap errors of the classifier templates are about half of the histogram errors, $0.48$ on average. The other two masses give mean $\chi^2/\mathrm{ndf}$ of $1.02$ and $1.58$ for the histograms and $1.32$ and $2.49$ for the classifier at $25$ and $100\GeV$, and ratios of the classifier and histogram template errors of $0.56$ and $0.47$. The classifier closure is therefore only approximate at $100\GeV$, and the template errors are inflated by $\sqrt{\chi^2/\mathrm{ndf}}$ in the fit.

The following numbers are for $\ma=50\GeV$. A BDT trained to separate signal from background gives a higher Asimov significance than the cut-based selection at all 15 coupling points, by $14\%$ to $25\%$, and the gain comes from a smaller background at an almost unchanged signal yield. At $\fa=10\TeV$ and $3000\ifb$ the cut-based significance exceeds $3$ only for $\CGG=0$ and $|\Caphi|\geq3$.

With the templates we estimated the $95\%$ C.L. allowed region in the $(\CGG,\Caphi)$ plane from Asimov data for three true points and for $\fa$ between $2$ and $10\TeV$. The allowed area grows with $\fa$. At $10\TeV$ it is $21\%$ of the scanned range for the true point $(0,10)$ and $90\%$ for $(1,10)$, so the parameters of the latter are practically unconstrained. The classifier templates give areas within $-0.9\%$ and $+5.5\%$ of the histogram templates. The shape information reduces the area by up to $34\%$ relative to a rate-only measurement with tight cuts. Dropping the interference terms changes the allowed area by about $3\%$ at most, but it moves the best-fit point away from the truth, in magnitude; the signs of the best-fit couplings are not fixed.

The data are Asimov data without fluctuations, the only systematic uncertainty is a $20\%$ normalisation of the background, which is estimated from four background processes with genuine photons, and the template uncertainty of the classifier is included through a fixed factor. The coupling $\CWW$ is fixed to one and $\fa$ is assumed to be known. Pseudo-experiments would be needed to test the coverage of the quoted regions.

\paragraph{Dependence on the ALP mass.}
The three masses show different behaviour. At $25\GeV$ the signal is small, the cut-based significance at $\fa=10\TeV$ is at most $1.58$, and the useful values of $\fa$ lie between $1$ and $5\TeV$. The photon isolation of the detector card removes the collimated photon pairs of light ALPs and leaves only $14\%$ of the signal events with two photons. The BDT is better than the cuts at all 15 points, by $14\%$ to $34\%$ with a mean of $27\%$
. At $100\GeV$ the photons are less collimated, the acceptance is higher and four of the five points with $\CGG=0$ exceed $5\sigma$ at $\fa=10\TeV$, with a maximum of $12.0$ (the fifth, $\Caphi=0$, reaches $4.7$), while the points with $\CGG=\pm1$ stay below $2.9$ because the photon branching ratio falls to about $11\%$. The BDT is better than the cuts at all 15 points, by $10\%$ to $24\%$, and by $11\%$ at $(0,10)$ relative to the best cuts of the scan. The classifier templates give allowed areas within $-0.3\%$ and $+6.6\%$ of the histogram templates, except for one small region at $\fa=2\TeV$ where the difference is $41\%$. The BDT therefore helps at all three masses, while the shape information in the templates matters most where the signal is large, at $50$ and $100\GeV$, and little at $25\GeV$. For $\ma=25$ and $100\GeV$ the allowed regions are symmetric under $\Caphi\to-\Caphi$, because the interference terms $\sigma_4$ and $\sigma_5$ are small, so the sign of $\Caphi$ is not determined. Relative to the rate-only measurement with tight cuts, the shape information reduces the allowed area by up to $8\%$ at $25\GeV$, $34\%$ at $50\GeV$ and $55\%$ at $100\GeV$.

\paragraph{Comparison with existing limits.}
We have compared the benchmark points with the existing limits on the photon coupling from light-by-light scattering in Pb+Pb collisions~\cite{ATLAS:2020hii}, on the gluon coupling from diphoton resonance searches~\cite{ATLAS:2022abz,CMS:2024yhz} and on the top coupling~\cite{Esser:2023fdo}, in terms of $g_{a\gamma\gamma}=4/f_a$ for $C_{WW}=C_{BB}=1$. For $C_{GG}=0$, the photon limit is the strongest one, and the benchmarks with $f_a=10$~TeV are excluded at all three masses. The smallest allowed values are $f_a\simeq 21.5$, $23.1$ and $13.5$~TeV for $(C_{GG},C_{a\phi})=(0,10)$ and $44.9$, $34.1$ and $15.5$~TeV for $(0,3)$, at $m_a=25$, $50$ and $100$~GeV, respectively. The top limit is the weakest one. For $C_{GG}=1$, the gluon-fusion diphoton limits are stronger than the photon limit and push the allowed region to $f_a\simeq 720$, $830$ and $970$~TeV for $(1,10)$. The method and the results of the previous sections are not changed by this, since the signal scales as $1/f_a^2$ and the conclusions on the interference terms hold for the rescaled values. At $m_a=25$ and $50$~GeV, the 95\% C.L. reach of the fit lies above the photon limit, so that the fit does not probe a region that is not already excluded. At $m_a=100$~GeV, the fit reach lies below the photon limit by a factor of about $1.5$ in $g_{a\gamma\gamma}$ for $C_{GG}=0$, and the fit still excludes part of the $(C_{GG},C_{a\phi})$ plane there. We note that the acceptance of the gluon-fusion limits is evaluated with our \texttt{Pythia8} setup, and that the limits are read from the published figures, so these numbers are estimates.

\paragraph{Outlook.}
Several steps are needed to turn these estimates into a measurement. Pseudo-experiments should replace the Asimov data and test the coverage of the regions. Backgrounds with jets or electrons that are misidentified as photons, which we neglect, must be added with a data-driven estimate. For light ALPs a reconstruction of merged photon pairs would recover part of the acceptance lost by the isolation. The BDT thresholds rest on a few hundred background Monte Carlo events, and larger samples would make the comparison with the cuts more precise. The coupling $\CWW$ and $\fa$ could be fitted together with $\CGG$ and $\Caphi$, which would test how far the three operators can be separated when all of them are free. The method of extracting squares and interference terms from a grid of simulated points with a multi-class classifier can also be applied to other processes with several interfering operators.

\acknowledgments
{The work was supported by the NSTC of Taiwan with grant no. NSTC 113-2112-M-007-041-MY3.
C.J.O. acknowledges the high-performance computing facilities provided by the National Tsing Hua University, Taiwan, which were used to run the simulations and conduct the Python-based analysis. We acknowledge the use of Claude Code (Anthropic) for assistance with code optimisation during the preparation of this work.  }

\section*{Code availability}
The code used in this work, including the event simulation setup, the histogram and classifier analysis, and the notebooks that produce all figures and tables, is available at \url{https://github.com/ouseph444/ALP-interference-ML}.

\bibliographystyle{JHEP}
\bibliography{bib}

@article{Alwall:2014hca,
    author = "Alwall, J. and Frederix, R. and Frixione, S. and Hirschi, V. and Maltoni, F. and Mattelaer, O. and Shao, H. -S. and Stelzer, T. and Torrielli, P. and Zaro, M.",
    title = "{The automated computation of tree-level and next-to-leading order differential cross sections, and their matching to parton shower simulations}",
    eprint = "1405.0301",
    archivePrefix = "arXiv",
    primaryClass = "hep-ph",
    reportNumber = "CERN-PH-TH-2014-064, CP3-14-18, LPN14-066, MCNET-14-09, ZU-TH-14-14",
    doi = "10.1007/JHEP07(2014)079",
    journal = "JHEP",
    volume = "07",
    pages = "079",
    year = "2014"
}

@article{Sjostrand:2014zea,
    author = {Sj{\"o}strand, Torbj{\"o}rn and Ask, Stefan and Christiansen, Jesper R. and Corke, Richard and Desai, Nishita and Ilten, Philip and Mrenna, Stephen and Prestel, Stefan and Rasmussen, Christine O. and Skands, Peter Z.},
    title = "{An introduction to PYTHIA 8.2}",
    eprint = "1410.3012",
    archivePrefix = "arXiv",
    primaryClass = "hep-ph",
    reportNumber = "LU-TP-14-36, MCNET-14-22, CERN-PH-TH-2014-190, FERMILAB-PUB-14-316-CD, DESY-14-178, SLAC-PUB-16122",
    doi = "10.1016/j.cpc.2015.01.024",
    journal = "Comput. Phys. Commun.",
    volume = "191",
    pages = "159--177",
    year = "2015"
}

@article{deFavereau:2013fsa,
    author = "de Favereau, J. and Delaere, C. and Demin, P. and Giammanco, A. and Lema{\^\i}tre, V. and Mertens, A. and Selvaggi, M.",
    collaboration = "DELPHES 3",
    title = "{DELPHES 3, A modular framework for fast simulation of a generic collider experiment}",
    eprint = "1307.6346",
    archivePrefix = "arXiv",
    primaryClass = "hep-ex",
    doi = "10.1007/JHEP02(2014)057",
    journal = "JHEP",
    volume = "02",
    pages = "057",
    year = "2014"
}

@article{Cacciari:2008gp,
    author = "Cacciari, Matteo and Salam, Gavin P. and Soyez, Gregory",
    title = "{The anti-$k_t$ jet clustering algorithm}",
    eprint = "0802.1189",
    archivePrefix = "arXiv",
    primaryClass = "hep-ph",
    reportNumber = "LPTHE-07-03",
    doi = "10.1088/1126-6708/2008/04/063",
    journal = "JHEP",
    volume = "04",
    pages = "063",
    year = "2008"
}

@article{Cacciari:2011ma,
    author = "Cacciari, Matteo and Salam, Gavin P. and Soyez, Gregory",
    title = "{FastJet User Manual}",
    eprint = "1111.6097",
    archivePrefix = "arXiv",
    primaryClass = "hep-ph",
    reportNumber = "CERN-PH-TH-2011-297",
    doi = "10.1140/epjc/s10052-012-1896-2",
    journal = "Eur. Phys. J. C",
    volume = "72",
    pages = "1896",
    year = "2012"
}

@article{Friedman:2001wbq,
    author = "Friedman, Jerome H.",
    title = "{Greedy function approximation: A gradient boosting machine.}",
    doi = "10.1214/aos/1013203451",
    journal = "Annals Statist.",
    volume = "29",
    number = "5",
    pages = "1189--1232",
    year = "2001"
}

@article{JMLR:v12:pedregosa11a,
  author  = {Fabian Pedregosa and Ga{{\"e}}l Varoquaux and Alexandre Gramfort and Vincent Michel and Bertrand Thirion and Olivier Grisel and Mathieu Blondel and Peter Prettenhofer and Ron Weiss and Vincent Dubourg and Jake Vanderplas and Alexandre Passos and David Cournapeau and Matthieu Brucher and Matthieu Perrot and {{\'E}}douard Duchesnay},
  title   = {Scikit-learn: Machine Learning in Python},
  journal = {Journal of Machine Learning Research},
  year    = {2011},
  volume  = {12},
  number  = {85},
  pages   = {2825--2830},
  url     = {http://jmlr.org/papers/v12/pedregosa11a.html}
}

@article{Cowan:2010js,
    author = "Cowan, Glen and Cranmer, Kyle and Gross, Eilam and Vitells, Ofer",
    title = "{Asymptotic formulae for likelihood-based tests of new physics}",
    eprint = "1007.1727",
    archivePrefix = "arXiv",
    primaryClass = "physics.data-an",
    doi = "10.1140/epjc/s10052-011-1554-0",
    journal = "Eur. Phys. J. C",
    volume = "71",
    pages = "1554",
    year = "2011",
    note = "[Erratum: Eur.Phys.J.C 73, 2501 (2013)]"
}

@article{Cranmer:2015bka,
    author = "Cranmer, Kyle and Pavez, Juan and Louppe, Gilles",
    title = "{Approximating Likelihood Ratios with Calibrated Discriminative  Classifiers}",
    eprint = "1506.02169",
    archivePrefix = "arXiv",
    primaryClass = "stat.AP",
    month = "6",
    year = "2015"
}

@article{Brehmer:2018kdj,
    author = "Brehmer, Johann and Cranmer, Kyle and Louppe, Gilles and Pavez, Juan",
    title = "{Constraining Effective Field Theories with Machine Learning}",
    eprint = "1805.00013",
    archivePrefix = "arXiv",
    primaryClass = "hep-ph",
    doi = "10.1103/PhysRevLett.121.111801",
    journal = "Phys. Rev. Lett.",
    volume = "121",
    number = "11",
    pages = "111801",
    year = "2018"
}

@article{Brehmer:2018eca,
    author = "Brehmer, Johann and Cranmer, Kyle and Louppe, Gilles and Pavez, Juan",
    title = "{A Guide to Constraining Effective Field Theories with Machine Learning}",
    eprint = "1805.00020",
    archivePrefix = "arXiv",
    primaryClass = "hep-ph",
    doi = "10.1103/PhysRevD.98.052004",
    journal = "Phys. Rev. D",
    volume = "98",
    number = "5",
    pages = "052004",
    year = "2018"
}

@article{Efron:1979bxm,
    author = "Efron, B.",
    title = "{Bootstrap Methods: Another Look at the Jackknife}",
    doi = "10.1214/aos/1176344552",
    journal = "Annals Statist.",
    volume = "7",
    number = "1",
    pages = "1--26",
    year = "1979"
}

@article{Esser:2023fdo,
    author = "Esser, Fabian and Madigan, Maeve and Sanz, Veronica and Ubiali, Maria",
    title = "{On the coupling of axion-like particles to the top quark}",
    eprint = "2303.17634",
    archivePrefix = "arXiv",
    primaryClass = "hep-ph",
    doi = "10.1007/JHEP09(2023)063",
    journal = "JHEP",
    volume = "09",
    pages = "063",
    year = "2023"
}

@article{Peccei1977a,
  author  = "Peccei, R. D. and Quinn, Helen R.",
  title   = "{CP Conservation in the Presence of Instantons}",
  journal = "Phys. Rev. Lett.",
  volume  = "38",
  pages   = "1440--1443",
  year    = "1977"
}

@article{Peccei1977b,
  author  = "Peccei, R. D. and Quinn, Helen R.",
  title   = "{Constraints Imposed by CP Conservation in the Presence of Instantons}",
  journal = "Phys. Rev. D",
  volume  = "16",
  pages   = "1791--1797",
  year    = "1977"
}

@article{Weinberg1978,
  author  = "Weinberg, Steven",
  title   = "{A New Light Boson?}",
  journal = "Phys. Rev. Lett.",
  volume  = "40",
  pages   = "223--226",
  year    = "1978"
}

@article{Wilczek1978,
  author  = "Wilczek, Frank",
  title   = "{Problem of Strong P and T Invariance in the Presence of Instantons}",
  journal = "Phys. Rev. Lett.",
  volume  = "40",
  pages   = "279--282",
  year    = "1978"
}

@article{Kim1979,
  author  = "Kim, Jihn E.",
  title   = "{Weak Interaction Singlet and Strong CP Invariance}",
  journal = "Phys. Rev. Lett.",
  volume  = "43",
  pages   = "103",
  year    = "1979"
}

@article{Shifman1980,
  author  = "Shifman, Mikhail A. and Vainshtein, A. I. and Zakharov, Valentin I.",
  title   = "{Can Confinement Ensure Natural CP Invariance of Strong Interactions?}",
  journal = "Nucl. Phys. B",
  volume  = "166",
  pages   = "493--506",
  year    = "1980"
}

@article{Dine1981,
  author  = "Dine, Michael and Fischler, Willy and Srednicki, Mark",
  title   = "{A Simple Solution to the Strong CP Problem with a Harmless Axion}",
  journal = "Phys. Lett. B",
  volume  = "104",
  pages   = "199--202",
  year    = "1981"
}

@article{Preskill1983,
  author  = "Preskill, John and Wise, Mark B. and Wilczek, Frank",
  title   = "{Cosmology of the Invisible Axion}",
  journal = "Phys. Lett. B",
  volume  = "120",
  pages   = "127--132",
  year    = "1983"
}

@article{Abbott1983,
  author  = "Abbott, L. F. and Sikivie, P.",
  title   = "{A Cosmological Bound on the Invisible Axion}",
  journal = "Phys. Lett. B",
  volume  = "120",
  pages   = "133--136",
  year    = "1983"
}

@article{Dine1983,
  author  = "Dine, Michael and Fischler, Willy",
  title   = "{The Not So Harmless Axion}",
  journal = "Phys. Lett. B",
  volume  = "120",
  pages   = "137--141",
  year    = "1983"
}

@article{Bagger1994,
  author        = "Bagger, Jonathan and Poppitz, Erich and Randall, Lisa",
  title         = "{The R axion from dynamical supersymmetry breaking}",
  journal       = "Nucl. Phys. B",
  volume        = "426",
  pages         = "3--18",
  year          = "1994",
  eprint        = "hep-ph/9405345",
  archivePrefix = "arXiv"
}

@article{Svrcek2006,
  author        = "Svrcek, Peter and Witten, Edward",
  title         = "{Axions In String Theory}",
  journal       = "JHEP",
  volume        = "06",
  pages         = "051",
  year          = "2006",
  eprint        = "hep-th/0605206",
  archivePrefix = "arXiv"
}

@article{Arvanitaki2010,
  author        = "Arvanitaki, Asimina and Dimopoulos, Savas and Dubovsky, Sergei and Kaloper, Nemanja and March-Russell, John",
  title         = "{String Axiverse}",
  journal       = "Phys. Rev. D",
  volume        = "81",
  pages         = "123530",
  year          = "2010",
  eprint        = "0905.4720",
  archivePrefix = "arXiv",
  primaryClass  = "hep-th"
}

@article{Cicoli2012,
  author        = "Cicoli, Michele and Goodsell, Mark and Ringwald, Andreas",
  title         = "{The type IIB string axiverse and its low-energy phenomenology}",
  journal       = "JHEP",
  volume        = "10",
  pages         = "146",
  year          = "2012",
  eprint        = "1206.0819",
  archivePrefix = "arXiv",
  primaryClass  = "hep-th"
}

@article{Visinelli2019,
  author        = "Visinelli, Luca and Vagnozzi, Sunny",
  title         = "{Cosmological window onto the string axiverse and the supersymmetry breaking scale}",
  journal       = "Phys. Rev. D",
  volume        = "99",
  number        = "6",
  pages         = "063517",
  year          = "2019",
  eprint        = "1809.06382",
  archivePrefix = "arXiv",
  primaryClass  = "hep-ph"
}

@article{Chang2000,
  author        = "Chang, Sanghyeon and Tazawa, Shinji and Yamaguchi, Masahiro",
  title         = "{Axion model in extra dimensions with TeV scale gravity}",
  journal       = "Phys. Rev. D",
  volume        = "61",
  pages         = "084005",
  year          = "2000",
  eprint        = "hep-ph/9908515",
  archivePrefix = "arXiv"
}

@article{BasteroGil2021,
  author        = "Bastero-Gil, Mar and Beaufort, Christophe and Santos, Daniel",
  title         = "{Solar axions in large extra dimensions}",
  journal       = "JCAP",
  volume        = "10",
  pages         = "048",
  year          = "2021",
  eprint        = "2107.13337",
  archivePrefix = "arXiv",
  primaryClass  = "hep-ph"
}

@article{Duffy2009,
  author        = "Duffy, Leanne D. and van Bibber, Karl",
  title         = "{Axions as Dark Matter Particles}",
  journal       = "New J. Phys.",
  volume        = "11",
  pages         = "105008",
  year          = "2009",
  eprint        = "0904.3346",
  archivePrefix = "arXiv",
  primaryClass  = "hep-ph"
}

@article{ChadhaDay2022,
  author        = "Chadha-Day, Francesca and Ellis, John and Marsh, David J. E.",
  title         = "{Axion dark matter: What is it and why now?}",
  journal       = "Sci. Adv.",
  volume        = "8",
  number        = "8",
  pages         = "abj3618",
  year          = "2022",
  eprint        = "2105.01406",
  archivePrefix = "arXiv",
  primaryClass  = "hep-ph"
}

@article{Chang2021,
  author        = "Chang, Chia-Hung Vincent and Chen, Chuan-Ren and Ho, Shu-Yu and Tseng, Shih-Yen",
  title         = "{Explaining the MiniBooNE anomalous excess via a leptophilic ALP-sterile neutrino coupling}",
  journal       = "Phys. Rev. D",
  volume        = "104",
  number        = "1",
  pages         = "015030",
  year          = "2021",
  eprint        = "2102.05012",
  archivePrefix = "arXiv",
  primaryClass  = "hep-ph"
}

@article{Yuan2022,
  author        = "Yuan, Guan-Wen and Zu, Lei and Feng, Lei and Cai, Yi-Fu and Fan, Yi-Zhong",
  title         = "{Is the W-boson mass enhanced by the axion-like particle, dark photon, or chameleon dark energy?}",
  journal       = "Sci. China Phys. Mech. Astron.",
  volume        = "65",
  number        = "12",
  pages         = "129512",
  year          = "2022",
  eprint        = "2204.04183",
  archivePrefix = "arXiv",
  primaryClass  = "hep-ph"
}

@article{Liu2023,
  author        = "Liu, Jia and Ma, Xiaolin and Wang, Lian-Tao and Wang, Xiao-Ping",
  title         = "{ALP explanation to the muon (g-2) and its test at future Tera-Z and Higgs factories}",
  journal       = "Phys. Rev. D",
  volume        = "107",
  number        = "9",
  pages         = "095016",
  year          = "2023",
  eprint        = "2210.09335",
  archivePrefix = "arXiv",
  primaryClass  = "hep-ph"
}

@article{Cheung2024a,
  author        = "Cheung, Kingman and Ouseph, C. J.",
  title         = "{Interpretation of excess in H$\to$Z$\gamma$ using a light axionlike particle}",
  journal       = "Phys. Rev. D",
  volume        = "110",
  number        = "5",
  pages         = "055016",
  year          = "2024",
  eprint        = "2402.05678",
  archivePrefix = "arXiv",
  primaryClass  = "hep-ph"
}

@article{Brivio2017,
  author        = "Brivio, I. and Gavela, M. B. and Merlo, L. and Mimasu, K. and No, J. M. and del Rey, R. and Sanz, V.",
  title         = "{ALPs Effective Field Theory and Collider Signatures}",
  journal       = "Eur. Phys. J. C",
  volume        = "77",
  number        = "8",
  pages         = "572",
  year          = "2017",
  eprint        = "1701.05379",
  archivePrefix = "arXiv",
  primaryClass  = "hep-ph"
}

@article{Georgi1986,
  author  = "Georgi, Howard and Kaplan, David B. and Randall, Lisa",
  title   = "{Manifesting the Invisible Axion at Low-energies}",
  journal = "Phys. Lett. B",
  volume  = "169",
  pages   = "73--78",
  year    = "1986"
}

@article{Bauer2019,
  author        = "Bauer, Martin and Heiles, Mathias and Neubert, Matthias and Thamm, Andrea",
  title         = "{Axion-Like Particles at Future Colliders}",
  journal       = "Eur. Phys. J. C",
  volume        = "79",
  number        = "1",
  pages         = "74",
  year          = "2019",
  eprint        = "1808.10323",
  archivePrefix = "arXiv",
  primaryClass  = "hep-ph"
}

@article{Sikivie1983,
  author  = "Sikivie, P.",
  title   = "{Experimental Tests of the Invisible Axion}",
  journal = "Phys. Rev. Lett.",
  volume  = "51",
  pages   = "1415--1417",
  year    = "1983",
  note    = "[Erratum: Phys. Rev. Lett. 52, 695 (1984)]"
}

@article{Riordan1987,
  author  = "Riordan, E. M. and others",
  title   = "{A Search for Short Lived Axions in an Electron Beam Dump Experiment}",
  journal = "Phys. Rev. Lett.",
  volume  = "59",
  pages   = "755",
  year    = "1987"
}

@article{Dobrich2019,
  author        = "D{\"o}brich, Babette and Jaeckel, Joerg and Spadaro, Tommaso",
  title         = "{Light in the beam dump - ALP production from decay photons in proton beam-dumps}",
  journal       = "JHEP",
  volume        = "05",
  pages         = "213",
  year          = "2019",
  eprint        = "1904.02091",
  archivePrefix = "arXiv",
  primaryClass  = "hep-ph",
  note          = "[Erratum: JHEP 10, 046 (2020)]"
}

@article{Bauer2017,
  author        = "Bauer, Martin and Neubert, Matthias and Thamm, Andrea",
  title         = "{Collider Probes of Axion-Like Particles}",
  journal       = "JHEP",
  volume        = "12",
  pages         = "044",
  year          = "2017",
  eprint        = "1708.00443",
  archivePrefix = "arXiv",
  primaryClass  = "hep-ph"
}

@article{Cheung2023,
  author        = "Cheung, Kingman and Ouseph, C. J.",
  title         = "{Axionlike particle search at Higgs factories}",
  journal       = "Phys. Rev. D",
  volume        = "108",
  number        = "3",
  pages         = "035003",
  year          = "2023",
  eprint        = "2303.16514",
  archivePrefix = "arXiv",
  primaryClass  = "hep-ph"
}

@article{CAST2017,
  author        = "Anastassopoulos, V. and others",
  collaboration = "CAST",
  title         = "{New CAST Limit on the Axion-Photon Interaction}",
  journal       = "Nature Phys.",
  volume        = "13",
  pages         = "584--590",
  year          = "2017",
  eprint        = "1705.02290",
  archivePrefix = "arXiv",
  primaryClass  = "hep-ex"
}

@article{Jaeckel2016,
  author        = "Jaeckel, Joerg and Spannowsky, Michael",
  title         = "{Probing MeV to 90 GeV axion-like particles with LEP and LHC}",
  journal       = "Phys. Lett. B",
  volume        = "753",
  pages         = "482--487",
  year          = "2016",
  eprint        = "1509.00476",
  archivePrefix = "arXiv",
  primaryClass  = "hep-ph"
}

@article{Ebadi2019,
  author        = "Ebadi, Javad and Khatibi, Sara and Mohammadi Najafabadi, Mojtaba",
  title         = "{New probes for axionlike particles at hadron colliders}",
  journal       = "Phys. Rev. D",
  volume        = "100",
  number        = "1",
  pages         = "015016",
  year          = "2019",
  eprint        = "1901.03061",
  archivePrefix = "arXiv",
  primaryClass  = "hep-ph"
}

@inproceedings{dEnterria2021,
  author        = "d'Enterria, David",
  title         = "{Collider constraints on axion-like particles}",
  booktitle     = "{Workshop on Feebly Interacting Particles}",
  year          = "2021",
  eprint        = "2102.08971",
  archivePrefix = "arXiv",
  primaryClass  = "hep-ex"
}

@article{Ren2021,
  author        = "Ren, Jie and Wang, Daohan and Wu, Lei and Yang, Jin Min and Zhang, Mengchao",
  title         = "{Detecting an axion-like particle with machine learning at the LHC}",
  journal       = "JHEP",
  volume        = "11",
  pages         = "138",
  year          = "2021",
  eprint        = "2106.07018",
  archivePrefix = "arXiv",
  primaryClass  = "hep-ph"
}

@article{Cheung2024b,
  author        = "Cheung, Kingman and Hsiao, Wanyon and Ouseph, C. J. and Wang, Chen",
  title         = "{Probing the gauge-boson couplings of axion-like particle at the LHC and high-luminosity LHC}",
  journal       = "JHEP",
  volume        = "05",
  pages         = "324",
  year          = "2024",
  eprint        = "2402.10550",
  archivePrefix = "arXiv",
  primaryClass  = "hep-ph"
}

@article{Bruggisser2024,
  author        = "Bruggisser, Sebastian and Grabitz, Lara and Westhoff, Susanne",
  title         = "{Global analysis of the ALP effective theory}",
  journal       = "JHEP",
  volume        = "01",
  pages         = "092",
  year          = "2024",
  eprint        = "2308.11703",
  archivePrefix = "arXiv",
  primaryClass  = "hep-ph"
}

@article{Cheung2024c,
  author        = "Cheung, Kingman and Lu, Chih-Ting and Ouseph, C. J. and Sarmah, Priyanka",
  title         = "{Exploring interference effects between two ALP effective operators at the LHC}",
  journal       = "JHEP",
  volume        = "09",
  pages         = "101",
  year          = "2024",
  eprint        = "2404.14833",
  archivePrefix = "arXiv",
  primaryClass  = "hep-ph"
}

@article{Ai2025,
  author        = "Ai, X. and others",
  title         = "{New physics search at the CEPC: a general perspective}",
  journal       = "Chin. Phys. C",
  volume        = "49",
  pages         = "123108",
  year          = "2025",
  eprint        = "2505.24810",
  archivePrefix = "arXiv",
  primaryClass  = "hep-ex"
}

@article{Cheung2025,
  author        = "Cheung, Kingman and Ouseph, C. J. and Kang, Sin Kyu",
  title         = "{Unveiling the invisible: ALPs and sterile neutrinos at the LHC and HL-LHC}",
  journal       = "JHEP",
  volume        = "04",
  pages         = "024",
  year          = "2025",
  eprint        = "2412.08212",
  archivePrefix = "arXiv",
  primaryClass  = "hep-ph"
}

@article{Chernozhukov2018,
  author        = "Chernozhukov, Victor and Chetverikov, Denis and Demirer, Mert and Duflo, Esther and Hansen, Christian and Newey, Whitney and Robins, James",
  title         = "{Double/debiased machine learning for treatment and structural parameters}",
  journal       = "Econom. J.",
  volume        = "21",
  number        = "1",
  pages         = "C1--C68",
  year          = "2018",
  eprint        = "1608.00060",
  archivePrefix = "arXiv",
  primaryClass  = "stat.ML"
}

@article{CMS2019LbL,
  author        = "Sirunyan, Albert M and others",
  collaboration = "CMS",
  title         = "{Evidence for light-by-light scattering and searches for axion-like particles in ultraperipheral PbPb collisions at $\sqrt{s_{NN}} = 5.02$ TeV}",
  journal       = "Phys. Lett. B",
  volume        = "797",
  pages         = "134826",
  year          = "2019",
  eprint        = "1810.04602",
  archivePrefix = "arXiv",
  primaryClass  = "hep-ex"
}

@article{Bonilla2021,
  author        = "Bonilla, Jose and Brivio, Ilaria and Gavela, M. B. and Sanz, Veronica",
  title         = "{One-loop corrections to ALP couplings}",
  journal       = "JHEP",
  volume        = "11",
  pages         = "168",
  year          = "2021",
  eprint        = "2107.11392",
  archivePrefix = "arXiv",
  primaryClass  = "hep-ph"
}

@techreport{ATLASmorphing2015,
  author      = "{ATLAS Collaboration}",
  title       = "{A morphing technique for signal modelling in a multidimensional space of coupling parameters}",
  institution = "CERN",
  number      = "ATL-PHYS-PUB-2015-047",
  address     = "Geneva",
  year        = "2015"
}

@article{Brehmer2020MadMiner,
  author        = "Brehmer, Johann and Kling, Felix and Espejo, Irina and Cranmer, Kyle",
  title         = "{MadMiner: Machine learning-based inference for particle physics}",
  journal       = "Comput. Softw. Big Sci.",
  volume        = "4",
  number        = "1",
  pages         = "3",
  year          = "2020",
  eprint        = "1907.10621",
  archivePrefix = "arXiv",
  primaryClass  = "hep-ph"
}

@article{Chen2021,
  author        = "Chen, Shankha and Glioti, Alfredo and Panico, Giuliano and Wulzer, Andrea",
  title         = "{Parametrized classifiers for optimal EFT sensitivity}",
  journal       = "JHEP",
  volume        = "05",
  pages         = "247",
  year          = "2021",
  eprint        = "2007.10356",
  archivePrefix = "arXiv",
  primaryClass  = "hep-ph"
}

@article{Knapen:2016moh,
    author = "Knapen, Simon and Lin, Tongyan and Lou, Hou Keong and Melia, Tom",
    title = "{Searching for Axionlike Particles with Ultraperipheral Heavy-Ion Collisions}",
    eprint = "1607.06083",
    archivePrefix = "arXiv",
    primaryClass = "hep-ph",
    doi = "10.1103/PhysRevLett.118.171801",
    journal = "Phys. Rev. Lett.",
    volume = "118",
    number = "17",
    pages = "171801",
    year = "2017"
}

@article{ATLAS:2022abz,
    author = "Aad, Georges and others",
    collaboration = "ATLAS",
    title = "{Search for boosted diphoton resonances in the 10 to 70 GeV mass range using 138 fb$^{-1}$ of 13 TeV pp collisions with the ATLAS detector}",
    eprint = "2211.04172",
    archivePrefix = "arXiv",
    primaryClass = "hep-ex",
    reportNumber = "CERN-EP-2022-183",
    doi = "10.1007/JHEP07(2023)155",
    journal = "JHEP",
    volume = "07",
    pages = "155",
    year = "2023"
}

@article{ATLAS:2020hii,
    author = "Aad, Georges and others",
    collaboration = "ATLAS",
    title = "{Measurement of light-by-light scattering and search for axion-like particles with 2.2 nb$^{-1}$ of Pb+Pb data with the ATLAS detector}",
    eprint = "2008.05355",
    archivePrefix = "arXiv",
    primaryClass = "hep-ex",
    reportNumber = "CERN-EP-2020-135",
    doi = "10.1007/JHEP03(2021)243",
    journal = "JHEP",
    volume = "03",
    pages = "243",
    year = "2021",
    note = "[Erratum: JHEP 11, 050 (2021)]"
}

@article{CMS:2024yhz,
    author = "Hayrapetyan, Aram and others",
    collaboration = "CMS",
    title = "{Search for a standard model-like Higgs boson in the mass range between 70 and 110 GeV in the diphoton final state in proton-proton collisions at $\sqrt{s}=13$ TeV}",
    eprint = "2405.18149",
    archivePrefix = "arXiv",
    primaryClass = "hep-ex",
    doi = "10.1016/j.physletb.2024.139067",
    journal = "Phys. Lett. B",
    volume = "860",
    pages = "139067",
    year = "2025"
}

\end{document}